\documentclass[12pt,letterpaper]{article}
\pdfoutput=1

\usepackage{microtype}
\usepackage[dvipsnames]{xcolor}
\usepackage{amsmath,amssymb,amsthm,booktabs,needspace}
\usepackage[numbers,sort&compress]{natbib}
\definecolor{darkblue}{rgb}{0.15,0.35,0.55}
\definecolor{reddish}{rgb}{0.65,0.2,0.2}
\usepackage[linktocpage=true,bookmarksdepth=2]{hyperref}
\hypersetup{
  colorlinks=true, citecolor=darkblue, linkcolor=reddish, urlcolor=darkblue,
  pdftitle={Rigidity and the M-theory Effective Action through Eight Derivatives},
  pdfauthor={Savdeep Sethi}
}

\makeatletter
\renewcommand\section{\@startsection{section}{1}{\z@}%
  {-3.5ex \@plus -1ex \@minus -.2ex}{2.3ex \@plus .2ex}%
  {\normalfont\large\bfseries}}
\renewcommand\subsection{\@startsection{subsection}{2}{\z@}%
  {-3.25ex \@plus -1ex \@minus -.2ex}{1.5ex \@plus .2ex}%
  {\normalfont\normalsize\bfseries}}
\makeatother
\newcommand{\ul}{\underline}
\newcommand{\minorheading}[1]{\subsubsection*{\ul{\normalfont\itshape #1}}}
\newtheorem{theorem}{Theorem}
\newcommand{\slsh}[1]{\mathord{\not\mathrel{#1}}}

\begin{document}
\pagenumbering{roman}
\begin{titlepage}
\begin{center}
December 20, 2026 \hfill \phantom{xxx}

\vspace{2cm}
{\Large\bfseries Rigidity and the M-theory Effective Action\\
through Eight Derivatives\par}

\vspace{1.25cm}
\textbf{Savdeep Sethi}\footnote{\href{mailto:sethi@uchicago.edu}{\texttt{sethi@uchicago.edu}}}\par
\vspace{0.2cm}
{\itshape Leinweber Institute for Theoretical Physics \& Enrico Fermi Institute\\
\& Kadanoff Center for Theoretical Physics,\\
University of Chicago, Chicago, IL 60637, USA\par}
\vspace{0.4cm}
\end{center}
\vspace{1.5cm}

\begin{abstract}
\baselineskip=18pt

Supergravity describes the leading interactions of M-theory in eleven
dimensions. By studying first-order deformations about flat space
with vanishing flux, we show that no new independent interactions
are possible through seven derivatives. At eight derivatives,
supersymmetry uniquely fixes the entire deformation, up to field
redefinitions and total derivatives, in terms of a single coefficient
appearing in the four-graviton amplitude. By exploiting supersymmetry
on $K3\times K3$, we determine the relative coefficient of the
$\epsilon_{11}\epsilon_{11}R^4$ interaction, which is invisible
in four-graviton scattering. We reconstruct the complete bosonic
eight-derivative action from scattering amplitudes through eight
points and test an eight-particle prediction by factorization.
We provide machine-readable couplings and illustrate cancellations
between curvature and flux terms on electric $\mathrm{AdS}_2$
backgrounds.
\end{abstract}
\end{titlepage}

\pagenumbering{arabic}
\linespread{1.25}\selectfont
\allowdisplaybreaks[2]
\widowpenalty=9000
\clubpenalty=9000
\tableofcontents

\section{Introduction}

\minorheading{Motivation}
There is a longstanding question in both field theory and gravity:
how much of the physics is determined by extended supersymmetry?
For the M-theory effective action in eleven dimensions, we will
argue that through eight derivatives the answer is essentially
everything. Once we specify the gravitational coupling, there
is just one more number to determine. It sets the overall
normalization of the first correction to eleven-dimensional
supergravity. We can determine this number by scattering
four gravitons in flat space.

A four-graviton experiment is a rather indirect way
to measure an interaction containing eight powers of the four-form
field strength. In the two-derivative theory no metric perturbation of the vacuum
sources a three-form at tree level. In fact, if we add a vertex containing
eight four-forms to the action, no tree amplitude with only external
gravitons will see it. Why, then, should the coefficient of an
$R^4$ interaction tell us anything about the answer to an experiment
with eight external three-forms?

Nonlinear supersymmetry relates the two experiments if both interactions
belong to the same invariant. But what rules out a second invariant
whose four-graviton amplitude vanishes? Its first interaction might
involve the four-form, or it might contain only gravitini. A classification
that starts by listing bosonic couplings would have to explain why
it is safe to ignore this last possibility.

We will therefore allow the first interaction to contain fermions and we place no
upper bound on the number of fields in it. We also allow the
supersymmetry transformations and their algebra to change. Even
if we knew the entire tree-level $S$-matrix, we would still have
to show that an interaction invisible in scattering could be
removed by a local field redefinition.

There is a practical reason to ask this question. In a background
supported by flux the Einstein equation relates the curvature to two powers
of the flux. A term with eight powers of the flux can then be just
as important as the purely gravitational interaction. Keeping only
the latter can miss a cancellation even on a product of constant
curvature spaces.

There are two rather different ways to arrive at the eight-derivative
interaction. One can start with the four-graviton amplitude
\cite{GreenGutperleVanhove1997OneLoop}. Deser and Seminara constructed
a local on-shell invariant from the four-particle tree amplitudes of
eleven-dimensional supergravity \cite{DeserSeminara1998,DeserSeminara2005}.
Wang and Yin subsequently conjectured that all eleven-dimensional
F-term supervertices have four external particles
\cite[Sec.~4.4]{WangYin2015}. A supervertex here is a local contact
amplitude which by itself satisfies the supersymmetry Ward identities.

Alternatively, one can start with the coupling $C_3\wedge X_8$
required by fivebrane anomaly cancellation, where
$C_3$ is the three-form potential and $X_8$ is an eight-form
quartic in the curvature \cite{DuffLiuMinasian1995}.
Howe and Tsimpis argued in superspace that this coupling determines
the correction, assuming that the invariant starts at least at fourth
order in fields and subject to a cohomological condition
\cite{HoweTsimpis2003}. The possibility of additional invariants
was explored by Sou\`eres and Tsimpis \cite{SoueresTsimpis2017}.
We would like to understand why specifying a four-graviton amplitude
should fix a coupling whose first matrix element involves five
particles.

\minorheading{The basic idea}
Consider the difference of two interactions with the same
four-graviton matrix element. Suppose we have removed the difference
through a given order in fields by local changes of variables.
The first remaining interaction would give a scattering amplitude
with no exchange diagrams. For $n\geq 4$ the supersymmetry Ward
identities allow us to choose four of the $n$ particles to be
gravitons. By varying the states of the other $n-4$ particles we
can recover every component of the original amplitude, including
those with external gravitini. Gauge invariance then
requires the amplitude to vanish as we take each momentum to zero.
For a graviton it must vanish at least quadratically. With enough
particles there are more zeros than a polynomial of degree eight
can have.

There are two complications. The first is to make this reasoning
work for an arbitrary number of particles in eleven dimensions.
The second is to show that a vertex which vanishes in scattering
can actually be removed by a local change of fields. Dividing by
a momentum invariant in this step would spoil the argument at
the next order in fields.

We also need an interaction which realizes the allowed amplitude.
We start with the coupling $C_3\wedge X_8$. It contributes
a source to the equation of motion for $C_3$. Integrating this
source over $K3\times K3$ gives the familiar membrane tadpole
\cite{VafaWitten1995,SethiVafaWitten1996}. We will use this tadpole
to show that a local field redefinition cannot remove the interaction.

\minorheading{Summary}
\begin{enumerate}
\item We find no independent local interactions at three through
seven derivatives and a single interaction at eight derivatives
up to an overall coefficient. We work to first order about flat
space with zero flux and identify actions related by local changes
of fields and total derivatives. Section~\ref{sec:unique} proves both the
absence of intermediate corrections and uniqueness at eight derivatives.
Section~\ref{sec:existence} establishes existence and relates
the four-graviton normalization to the coefficient of $C_3\wedge X_8$.
We also determine the relative coefficient of the
$\epsilon_{11}\epsilon_{11}R^4$ term, which first contributes to
graviton scattering at five points. The construction in
Section~\ref{sec:existence} requires a few ideas from commutative
algebra. We explain these ideas as they arise.

\item In Section~\ref{sec:action} we reconstruct the bosonic action
in a particular choice of fields. Schematically, writing $G=dC_3$,
we find
\[
\begin{split}
 S_8={}&\beta\int C_3\wedge X_8+b_4\int {\rm vol}_{11}\,
 \big[{\cal R}^4+F_{4,5}+R^2G^4+RG^5\nabla+G^6\nabla^2\\
 &\hspace{42mm}{}+RG^6+G^7\nabla+G^8\big].
\end{split}
\]
Here $\mathcal R^4$ denotes the pure curvature terms and $F_{4,5}$
collects the interactions involving flux with a combined total of four or
five curvature tensors and field strengths. We count each $R$ and
$G$ once, regardless of how many derivatives act on it. Thus
$F_{4,5}$ includes, for example, $(\nabla G)^4$, $R^2(\nabla G)^2$
and $R^3G^2$. The term $R^2G^4$, by comparison, has six factors. Each symbol stands
for a sum of contractions, with $\nabla$ counting covariant derivatives.
Once the lower-point interactions are fixed, seven- and
eight-particle scattering determines the remaining 579 couplings
in this choice of fields.
We specify the amplitude inputs and provide the contractions and
their coefficients in machine-readable form.

\item Section~\ref{sec:checks} tests the action using eight-particle
scattering and solutions with parallel flux. For a family of
electric solutions the correction to the local density vanishes
when three fluxes have equal magnitude. We discuss the implications
and limitations of these results in Section~\ref{sec:discussion}.
\end{enumerate}

\section{Rigidity through eight derivatives}
\label{sec:unique}
\subsection{The local deformation problem}

We consider higher-derivative corrections to eleven-dimensional
supergravity, found by Cremmer, Julia and Scherk
\cite{CremmerJuliaScherk1978}. We work to first order in the
coefficient of the correction, allowing for corresponding
changes in the supersymmetry transformations and their algebra.

In counting derivatives, as usual, we assign weight one to a momentum and a
gravitino weight $1/2$. Both $G_4=dC_3$ and a pair of gravitini
then count as one derivative. The metric and $C_3$ have weight
zero. At a given weight $w$ we can have arbitrarily many
undifferentiated fields.

We normalize the two-derivative bosonic action as
\begin{equation}
 S_{\rm bos}^{(2)}=\frac{1}{2\kappa_{11}^2}
 \int\left(R*1-\frac12 G_4\wedge *G_4
 -\frac16 C_3\wedge G_4\wedge G_4\right),
 \qquad G_4=dC_3 .
 \label{eq:two-derivative-action}
\end{equation}
We use the convention $2\kappa_{11}^2=(2\pi)^8\ell_p^9$.
In what follows we suppress the common factor
$1/(2\kappa_{11}^2)$ in the action, including in the
eight-derivative corrections.

A convenient way to keep track of all the changes is to use the
Batalin--Vilkovisky (BV) formalism. The proper classical master action
$\mathcal S_0$ contains the 11-d SUGRA action, the gauge transformations
with their parameters replaced by ghosts, and the relations among
these transformations. Antifields are the variables conjugate to
the fields and ghosts under the BV bracket. For example, the
coefficient of a term linear in the antifield $\phi^*$ gives the
transformation of the corresponding field $\phi$. Terms quadratic in antifields allow
the supersymmetry algebra to close only on the equations of motion.

The BRST differential $s_0$ acts on any functional $F$ as follows,
\[
 s_0 F=(\mathcal S_0,F),
\]
where the parentheses denote the BV antibracket. The classical
master equation $(\mathcal S_0,\mathcal S_0)=0$ implies $s_0^2=0$.
To first order we must solve
$s_0\mathcal S_w=0$ for the correction to the master action.
Adding $s_0 B$ amounts to a local canonical change of variables,
which includes a field redefinition. For local Lagrangians we
also identify terms differing by a total derivative. We denote by $\mathcal D_w$ the real vector space of inequivalent
first-order local deformations of eleven-dimensional supergravity
at derivative weight $w$. Its dimension counts the number of
independent couplings at that order. In BV terminology this is
the local cohomology of $s_0$ modulo $d$ at ghost number zero,
form degree eleven and weight $w$.

We work on a contractible patch about flat space with no flux.
A local expression at a point $x$ depends only on the fields
and their derivatives at $x$, up to some finite order. We allow
ordinary partial derivatives, require covariance under the background
Poincar\'e group and exclude explicit coordinate dependence. We use
formal power series in the fluctuations, ghosts and antifields.
The same bound on the derivative order applies to every term
in a given series. Changes of variables
must be regular at the vacuum. We fix the vacuum, the massless
one-particle representation and the global and boundary data.

\begin{theorem}\label{thm:classification}
For local deformations in this domain,
\[
 \dim_{\mathbb R}\mathcal D_w=
 \begin{cases}
  0 & w=3,4,5,6,7,\\
  1 & w=8 .
 \end{cases}
\]
Two weight-eight deformations with the same four-graviton amplitude
are equivalent.
\end{theorem}

The restriction to local deformations matters even below eight
derivatives. Tsimpis found a deformation at order $\ell_p^3$ which
can be absorbed locally by shifting $C_3$ by a gravitational
Chern--Simons three-form \cite[Sec.~4]{Tsimpis2004}. Its exterior
derivative is proportional to $\operatorname{tr}R^2$. On a spacetime
with nonzero first Pontryagin class this shift can change the flux
quantization condition \cite{WittenFlux1996,Tsimpis2004}. Our
classification concerns local interactions about flat space and
keeps the global data fixed.

To see why a first-order calculation suffices, let
\(\mathcal S_w\) be the first correction to the master action
\(\mathcal S_0\) and let \(w>2\) be the weight of this correction.
The BV bracket of terms of weights
\(u\) and \(v\) has weight \(u+v-2\). At weight \(w\) the
master equation therefore reduces to \(s_0\mathcal S_w=0\).
If the class vanishes, a canonical transformation generated at
weight \(w\) removes \(\mathcal S_w\) and changes only terms
of higher weight in the remaining action. Repeating this
argument leaves a single coefficient through weight eight.
The bracket of the weight eight correction with itself first
enters at weight fourteen. We leave the question of a possible
obstruction there open, and in this analysis we work in the uncompactified
theory.

The proof has three parts. First we use the supersymmetry Ward
identities to recover an $n$-point amplitude from its components
with four specified gravitons. Next we use soft limits to exclude
an independent interaction starting at higher multiplicity. At
each step we must show that a vertex invisible in scattering can
be removed locally before going on to the next order in fields.
This gives an upper bound on $\dim\mathcal D_8$. In
Section~\ref{sec:existence} we will construct a nontrivial interaction
which saturates it.

We take all momenta incoming, use signature $(-+\cdots+)$ and
allow complex momenta and polarizations. The first nonzero
tree amplitude of a deformation, after removing lower vertices,
is a contact amplitude. It is polynomial in momenta, multilinear
in the external wave functions and vanishes if we replace any
polarization by a pure gauge wave. Since there are no exchange
diagrams at this order, it must satisfy the 32 supersymmetry Ward
identities by itself. We call such a solution a supervertex.

For a nonzero null momentum $p$, the condition $p\cdot e=0$
defines a ten-dimensional space $p^\perp$. Since $p^2=0$, this
space contains $p$ itself. To see why we should identify $e$ with
$e+\lambda p$, consider a graviton polarization $e_\mu e_\nu$
with $e^2=0$. The shift changes the polarization by
\[
 \lambda(p_\mu e_\nu+p_\nu e_\mu)+\lambda^2 p_\mu p_\nu,
\]
which is a linearized diffeomorphism. The physical transverse
space is therefore the nine-dimensional quotient
$p^\perp/\mathbb C p$. On this space the graviton and three-form
polarizations are a symmetric traceless tensor and a three-form,
respectively. They transform in the $\mathbf{44}$ and $\mathbf{84}$
of the massless little group $\operatorname{Spin}(9)$.

The gravitino polarization is a vector-spinor $\psi_i$. For each
transverse direction $i=1,\ldots,9$, $\psi_i$ is a 16-component
spinor of $\operatorname{Spin}(9)$. The gamma trace $\gamma^i\psi_i$,
formed with the nine-dimensional gamma matrices, is itself a spinor.
The condition $\gamma^i\psi_i=0$ therefore removes 16 components,
leaving $9\times16-16=128$ physical polarizations. This gamma-traceless
vector-spinor transforms in the $\mathbf{128}$ of $\operatorname{Spin}(9)$.

At fixed spinor wave functions an amplitude
with $f$ external gravitini has momentum degree $w-f/2$.
A $2\pi$ rotation rules out odd $f$, so action terms
have integral weight. We impose no parity condition.

The ghosts for diffeomorphisms,
local supersymmetry and three-form gauge transformations have weights $-1,-1/2,-1$.
The transformation $\delta C_3=d\Lambda_2$ is unchanged by
$\Lambda_2\to\Lambda_2+d\Lambda_1$, and $\Lambda_1$ itself is
defined modulo $d\Lambda_0$. The corresponding ghosts for these
redundancies have weights $-2,-3$ and
ghost numbers two and three. The Lorentz ghost has weight zero.
An antifield for a variable of weight $a$ and ghost number $g$
has weight $2-a$ and ghost number $-1-g$. Thus $s_0$ has weight
zero. Weight plus ghost number is nonnegative on every generator
and equals one on a derivative, giving a uniform derivative bound
even in the antifield recursion. The Lorentz ghost antifield has
zero shifted weight. We therefore fix the total generator order
before using the bound on antifield number.

\subsection{What can be learned by specifying four gravitons?}
\label{sec:ward}
At $n$ points we select four gravitons and
leave the other $n-4$ states arbitrary. This is a statement
about the components of an $n$-particle amplitude. Relating
different multiplicities will require locality.

Let the span of the momenta be $W$. Suppose $W^\perp$ contains a
nondegenerate two-plane with null basis $e_\pm$ and $e_+\cdot e_-=1$.
Under rotations in this plane the supersymmetry parameters $S$
split into two spaces of charges $\pm\frac12$, denoted by $S_\pm$ of dimension sixteen. On leg $i$, the
quadratic form of the supercharge generators is proportional to
$B_i(\epsilon,\eta)=\epsilon^{\mathsf T}C\slsh{p}_i\eta$,
where $C$ is the spin pairing. The spinors that pair to zero with every other spinor form $\ker\slsh{p}_i$.
The matrix $\slsh{p}_i=p_{i\,a}\Gamma^a$ preserves the two charges, as it anticommutes with
both plane gamma matrices. Denote the chosen two-plane by $W_{\rm plane}$. A null
$r\in W_{\rm plane}^\perp$ with
$p_i\cdot r\ne0$ gives the identity
$\slsh{p}_i\slsh{r}+\slsh{r}\slsh{p}_i=2p_i\cdot r$. Thus
$\ker\slsh{p}_i=\operatorname{im}\slsh{p}_i$ on each half and both
ranks are eight.
Rotation invariance makes the same-charge pairings zero and the
opposite-charge induced pairing nondegenerate.

This gives the familiar fermionic oscillator construction of the
one-particle multiplet. There are eight creation operators and
eight annihilation operators. The space of states is the exterior
algebra $\Lambda E_i$ of the creation operators, with
$E_i=S_+/(\ker\slsh{p}_i\cap S_+)$. The opposite half acts by contraction.
The charges of a transverse vector are $1,-1,0^{\oplus7}$. The three-form and
gamma-traceless vector-spinor have maximal absolute spin weights one
and $3/2$, while the two weight $\pm2$ states in the graviton are
$e_\pm^2$. Eight creation operators of spin weight $1/2$ therefore
take the weight $-2$ vacuum to the weight $+2$ top state. Dualizing the
graded module for a multilinear amplitude interchanges top and bottom
gravitons and preserves their identities.

Take generic momenta with $p_1\cdot p_2\ne0$ and
$p_3\cdot p_4\ne0$, and put $E=\bigoplus_i E_i$. We can represent
$\Lambda E$ by polynomials in eight Grassmann variables on each leg.
For $\epsilon\in S_+$, let $[\epsilon]_i$ denote its class in $E_i$.
The corresponding total supercharge acts by exterior multiplication
by $\ell(\epsilon)=([\epsilon]_1,\ldots,[\epsilon]_n)$. A basis of
$S_+$ gives sixteen such vectors $\ell_1,\ldots,\ell_{16}$ spanning
a subspace $L\subset E$.

The other sixteen supercharges act as fermionic annihilation
operators. For $\eta\in S_-$, the pairing $B_i$ on leg $i$ gives
a linear functional on $E_i$. Summing over the legs gives a linear
functional $m_\eta$ on $E$. As $\eta$ varies, these functionals
span a subspace $M\subset E^*$. Contraction with $m\in M$ is simply
Grassmann differentiation. In a basis $u_A$ of $E$ with corresponding
Grassmann variables $\theta^A$, we have
\[
 \iota_m=\sum_{A=1}^{8n}m(u_A)\frac{\partial}{\partial\theta^A}.
\]
For example, $\iota_m(u\wedge v)=m(u)v-m(v)u$ for $u,v\in E$.
The anticommutator of $\iota_m$ with exterior multiplication by
$\ell\in L$ is $m(\ell)$ times the identity. Momentum conservation gives
\[
 m_\eta(\ell(\epsilon))=\sum_i B_i(\epsilon,\eta)
 =\epsilon^{\mathsf T}C\left(\sum_i\slsh{p}_i\right)\eta=0.
\]
Thus every $m\in M$ vanishes on $L$.

The projection $L\to E_1\oplus E_2$ is
an isomorphism if $p_1\cdot p_2\ne0$ since the intersection of the two slash
kernels is zero by the Clifford anticommutator, and both spaces have
dimension sixteen. The second condition likewise ensures that $M\to E_3^*\oplus E_4^*$ is an isomorphism.

From each Grassmann variable on the remaining legs we can therefore
subtract a linear combination of the variables on legs 3 and 4
so that all sixteen contraction operators annihilate the difference.
For each $x\in E_{\rm ext}=\bigoplus_{i\ge5}E_i$, choose the unique
$b(x)\in E_3\oplus E_4$ with $m(b(x))=m(x)$ for every $m\in M$.
The subspace $R=\{x-b(x)\}$ intersects $L$ trivially and
$\ker M=L\oplus R$ by dimension. Therefore all Ward solutions have
the form
\begin{equation}
 {\cal A}=(\ell_1\wedge\cdots\wedge\ell_{16})\wedge F(R),
 \qquad F\in\Lambda E_{\rm ext}.
 \label{eq:ward}
\end{equation}
Indeed, the wedge equations require every $\ell_\alpha$ factor.
The contraction equations exclude the coordinates dual to $M$ from
the remaining exterior monomials. Project onto all sixteen
coordinates of legs 1 and 2 and none of legs 3 and 4. Since $R$ has no
component on legs 1 and 2, the projection equals $F$ times the nonzero
determinant of the projection of $L$ onto $E_1\oplus E_2$. The components we have selected are precisely the amplitudes with two
$e_+^2$ and two $e_-^2$ gravitons and arbitrary other states. This
determines the full superamplitude at each such momentum configuration.
It applies when the generic momentum span is a five- or six-plane,
as required at six and seven points.

The decomposition under transverse rotations is the one used by
Wang and Yin, Sec.~4.4, Eqs.~(4.20)--(4.25) \cite{WangYin2015}.
The polarization determination above is an eleven-dimensional
extension of the four-dimensional component-basis technique of
Elvang, Freedman and Kiermaier, Secs.~3.1 and 3.3
\cite{ElvangFreedmanKiermaier2010Ward}. We need neither a classification in terms of F-terms nor a restriction
to four-dimensional momenta at six or seven points.

\subsection{What if the momenta span more than nine dimensions?}
At sufficiently high multiplicity there need be no common transverse
two-plane. The key observation is that we only need a plane
orthogonal to the four momenta we have selected. For generic
kinematics we can always choose one. On these four legs we have
the same oscillator description as in Section~\ref{sec:ward}.

Recall that we selected the filled states on legs 1 and 2 and the
vacua on legs 3 and 4. With eight Grassmann variables per leg,
the corresponding term has degrees $(8,8,0,0)$ on these four legs.
We now perform a Grassmann Fourier transform on legs 1 and 2.
On each leg the transform takes degree $k$ to degree $8-k$.
In particular, setting the Fourier variables to zero leaves an
integral over the eight original Grassmann variables, which picks
out the coefficient of their product. The degrees on legs 3 and 4
are unchanged. Thus the four-graviton component now has degrees
$(0,0,0,0)$. It is the constant term in the 32 Grassmann variables
$\theta^a$ on these four legs, with the states on all other legs
still arbitrary.

The two isomorphisms of Section~\ref{sec:ward} imply that the
coefficients of the Grassmann derivatives on these four legs form
an invertible \(32\times32\) matrix. After
inverting the matrix, the Ward operators on the graded tensor product are
\begin{equation}
  D_a=\partial_{\theta^a}+B_{ab}\theta^b+T_a ,
  \label{eq:directanchor}
\end{equation}
where \(T_a\) acts on the remaining legs and preserves the degree in $\theta$.
Those legs can mix creation and contraction and need not be
transverse to the plane.

Expand the superamplitude $\Psi=\sum_k\Psi_k$ in powers of $\theta$.
If the four-graviton component $\Psi_0$ vanishes, the smallest nonzero \(\Psi_k\) has \(k>0\).
The degree \(k-1\) term of \(D_a\Psi=0\) is
\(\partial_{\theta^a}\Psi_k=0\) for each \(a\).
Multiplying by \(\theta^a\) and summing gives \(k\Psi_k=0\), a
contradiction. The first two nonorthogonal legs already give 32 independent
total supercharges. Their mutual anticommutators vanish by
momentum conservation, so they act like 32 independent fermionic
annihilation operators. The space of states they annihilate has
dimension $2^{8n-32}=256^{n-4}$, precisely the number of components
of $\Psi_0$. Thus each choice of $\Psi_0$ determines one solution.
We can reconstruct the remaining components recursively from
\[
 \Psi_{k+1}=-\frac{1}{k+1}\sum_a\theta^a
                (T_a\Psi_k+B_{ab}\theta^b\Psi_{k-1}),\qquad \Psi_{-1}=0 .
\]
The formula follows from \eqref{eq:directanchor} and the exterior
number operator.

In the nine-dimensional uplift of Wang and Yin, at most nine
independent momenta lie in the plane~\cite[Sec.~4.4]{WangYin2015}. Starting
at eleven legs, the restriction misses generic configurations.
For example the tensor $\epsilon(p_1,\ldots,p_{10},v)$
vanishes identically there but can be nonzero in eleven dimensions.
In the eleven-point example of Appendix~\ref{app:kinematics} take $v=e_{10}$.
It already costs ten derivatives. Inserting polarization indices
instead can lower that cost, so counting this example alone would
be insufficient. Both the Ward identities and the soft limits below apply to
either parity. By working directly with eleven-dimensional momenta
we automatically impose the relations among their scalar products.
Total derivatives vanish by momentum conservation.

\subsection{The unique four-point amplitude}
At four points there are no states left to specify. At fixed generic
momenta the space of solutions of \eqref{eq:ward} is one-dimensional.
We take the polynomial $R^4$ superamplitude as a
basis~\cite[Sec.~4.4]{WangYin2015}. The ratio of any other
local solution to this amplitude is a rational function of the
Mandelstam invariants $(s,t,u)$, where
\((s,t,u)=-2(p_1\cdot p_2,p_1\cdot p_3,p_1\cdot p_4)\)
and \(s+t+u=0\).
Indeed, generic ordered triples of momenta with the same scalar
products are related by a proper complex Lorentz transformation.
We can choose momenta rationally in these scalar products by taking $p_i=a_i+\frac12\sum_j(p_i\cdot p_j)b_j$ in
a basis of mutually dual null vectors with $a_i\cdot b_j=\delta_{ij}$. To rule out a pole of the ratio along any curve in the $(s,t)$
plane, it suffices to find one nonzero component of the $R^4$
amplitude at a generic point on that curve. For $stu\ne0$ the
four-graviton helicity amplitude $\langle12\rangle^4[34]^4$ suffices.
On $s=0$ with $t\ne0$ choose $p_2=-p_1,\ p_4=-p_3$, and take
negative helicities on legs 1 and 3. Their bracket and its
positive complement are nonzero. Physical wave frames are
regular there and nearby generic points exist. A pole of the
ratio would contradict local polynomial regularity. Crossing
gives the same conclusion on $t=0$ and $u=0$. The ratio is therefore
a symmetric polynomial in $(s,t,u)$, in
$\mathbb C[st+su+tu,stu]$. Since the $R^4$ amplitude has weight eight,
there is no solution of lower weight. At weight eight the ratio
is constant.
Equivalently the four-point bound follows by applying the helicity
degree count in Appendix~\ref{app:kinematics} to generic triples of independent momenta,
which always fit in a nondegenerate four-plane. The existence
argument below then supplies a nonzero generator.

\subsection{Soft limits and higher-point interactions}
\label{sec:soft}
A contact amplitude is a polynomial before restriction to the
physical waves. We will use this fact twice, first to count zeros
at one soft momentum and then to arrange many of these zeros on
a single complex line.

The absence of independent higher-point supervertices at eight
derivatives is suggested by the conjecture of Wang and Yin
\cite[Sec.~4.4]{WangYin2015}. Shaibat has recently proposed an
exclusion of supervertices with five or more legs below sixteen
derivatives \cite{Shaibat}. Here we also need to show that a vertex
which vanishes in scattering can be removed by a local field
redefinition.

We first need to vary one soft momentum while keeping the other
particles on shell and conserving momentum. An infinitesimal change
of a hard null momentum $p_i$ lies in $p_i^\perp$. Two noncollinear
hard momenta suffice since the only vector orthogonal to both tangent
spaces is zero. We can therefore choose the hard momenta and their
physical polarizations analytically as the soft momentum goes to zero.

For the zeroth Taylor coefficient $U$ at one soft leg, the gauge
identity with soft null direction $q$ yields the following conditions.
For a graviton $Uq\parallel q$ for each $q$ forces $U$ to be a trace,
as can be tested on $e_i\pm i e_j$ in a complex orthonormal frame.
For an alternating form it gives $q^\flat\wedge\iota_q U=q^2 B$,
with $B$ constant. Evaluation at the frame vectors gives the
same $B$ for each wedge-contraction projector. Summing them gives
$B=(3/11)U$. Since the left operators are projectors, $U=0$.
For a gravitino the gauge parameter lies in
$\ker\slsh q=\operatorname{im}\slsh q$ at nonzero null $q$.
The identity $\slsh q\,q_\mu U^\mu=q^2B$ yields
$U^\mu=\Gamma^\mu B$ in the orthonormal frame, a physical gamma
trace. All these conditions give one soft zero.

For a graviton the first Taylor coefficient has the form
$q^\rho T_{\mu\nu\rho}$ with $T$ symmetric in $\mu,\nu$.
Let $V_\nu=q^\mu q^\rho T_{\mu\nu\rho}$. The gauge identity gives
$q\wedge V=0$ on the null cone. In particular, $V_i$ vanishes
when $q_i=0$ and $q^2=0$. On the hyperplane $q_i=0$ the quadratic
form $V_i$ must therefore be proportional to the restriction of
$q^2$. We can see this by evaluating it on $e_j\pm\mathrm{i} e_k$ for
distinct $j,k$ different from $i$. The off-diagonal entries vanish
and the diagonal entries are equal. Thus
\[
 V_i=q_i L_i(q)+b_i q^2 \qquad \text{(no sum on $i$)},
\]
where $L_i$ is linear and $b_i$ is constant. On the null cone
$q_iq_j(L_i-L_j)=0$, so the linear forms agree for generic null
$q$. Since null vectors span the space, all the $L_i$ are the
same linear form $a\cdot q$. We obtain
$V_\nu=q_\nu(a\cdot q)+q^2b_\nu$ and hence
\[
 T_{\mu\nu\rho}
  =g_{\mu\nu}(a_\rho-b_\rho)+g_{\mu\rho}b_\nu+g_{\nu\rho}b_\mu,
\]
by comparing symmetric coefficients. This contributes a second
soft zero on physical traceless transverse gravitons. It is the
local-contact version of the gravitational soft gauge argument
\cite{BernDaviesDiVecchiaNohle2014}.

At $6\le n\le12$ take generic rank $n-1$ momenta. Keep one leg
hard by $p(z)=p+zq$, with $q=\sum_{i\ne{\rm hard}}a_i p_i$ null
and orthogonal to $p$. Set the other $p_i(z)=(1-a_i z)p_i$.
Modulo $p$, the available null $q$ span the nondegenerate transverse
subspace $\bar W=(W\cap p^\perp)/\mathbb C p$ of dimension $n-3$.
Indeed, each equality $a_i=a_j$ cuts a proper hyperplane there since
its coefficient vector cannot be proportional to the row of
nonzero $p\cdot p_i$. Excluding finitely many such hyperplanes
does not change the span of the irreducible null quadric.
Adding a multiple of $p$ makes all $a_i$ nonzero. There are $n-1$
distinct simple soft points and every shifted graviton doubles its
zero. At each root two other non-hard momenta remain noncollinear.

The following spanning statements permit fixed waves on the
hard leg. For gravitons take null dyads in $q^\perp$ in the
nine-dimensional transverse space. Here a null dyad is a
polarization $e_\mu e_\nu$ with $e^2=0$. A quadratic functional annihilating
them restricts to a metric trace on each $q^\perp$ and the traces
agree on their pairwise intersections. Subtract the common
trace. The remainder is divisible by three distinct linear
factors from three allowed $q$ and is zero by degree. For forms
the fixed waves span $\Lambda^3q^\perp$ for each $q$. A functional
annihilating all such waves is divisible by each of the associated
$q^\flat$ as an exterior form. It is zero for four independent
$q$, and the sole missing line for three independent $q$ is dual
to $\Lambda^3\bar W$.

The most delicate case occurs at six points with four gravitons
and two three-forms. If we keep a graviton hard, the other three
gravitons and the two three-forms give only $3\times 2+2=8$ zeros,
counted with multiplicity. At eight derivatives the polynomial in
$z$ can have degree eight. We need one more zero. Keeping a three-form
hard gives $4\times 2+1=9$ zeros, provided we can supply the missing
polarization without increasing the degree of the polynomial.

We obtain the missing hard three-form wave by taking
$\iota_{p+zq}\iota_r\operatorname{vol}_W$ with $r\in W$,
$q\cdot r=0$ and $p\cdot r\ne0$. In a Witt basis
$(p,r,q,q^*,v)$ it has a nonzero initial component proportional
to $q^\flat\wedge(q^*)^\flat\wedge v^\flat$. Its top coefficient
has a $q^\flat$ factor and is pure gauge for momentum $q$. At
$z=\infty$, uniformly divide the momenta by $z$. The possible extra
leading power from this moving wave vanishes by particle gauge
invariance at those limiting momenta, so the original degree bound
holds. The construction is analytic at the soft points.

There are now enough zeros for every component selected by
\eqref{eq:ward}. At six points two gravitini leave four gravitons,
giving at least $5+3=8$ zeros against degree seven by holding a
graviton hard. All-boson components with at least five gravitons
give at least nine zeros against degree eight the same way.
At seven and eight points a hard graviton always suffices since
there are at least $n-1+3>8$ zeros. Consequently the entire
supervertex vanishes at $n=6,7,8$.

The same count with one hard graviton suffices through twelve
points for $n\geq9$. At still higher multiplicity we can rescale
every momentum and obtain at least $n$ zeros. At five points the
four graviton helicities already exhaust the eight derivatives,
leaving no room for the required soft zero of the fifth particle.
At three points we must impose the local supersymmetry identity
before restricting to real momenta. We give these arguments and
the extension to exceptional configurations in
Appendix~\ref{app:kinematics}.

\subsection{From scattering to a local change of fields}
\label{sec:removal}
By weak gauge invariance we mean invariance up to the equations
of motion and a total derivative. The essential local statement is
that for $n\geq3$ a weakly gauge invariant vertex which vanishes on generic physical waves is a
sum of free equations of motion times local polynomials and a
divergence. On a patch with all momenta nonzero, the equations
and the gauge identities reduce the vertex to its physical
polarizations. Such a calculation alone could lose a class
supported at zero momentum. Appendix~\ref{app:locality} shows
that the quotient by the equations and total momentum has no
such submodule. The proof retains the gauge components until the
gauge identities have been imposed.
Appendix~\ref{app:quadratic} treats the quadratic terms separately. In particular, the gravitino kernel at weight
three already has the two powers of momentum needed for local
removal.

Expand the deformation density as $a_0+a_1+\ldots$ in antifield
number. Here $a_0$ corrects the action and $a_1$ describes the first
change in the transformations. Write $\delta$ for the part of
$s_0$ lowering antifield number and $\gamma$ for the part preserving
it. The Koszul--Tate differential $\delta$ sends the field antifields
to the equations of motion. Its higher stages incorporate the
Noether identities and the relations among them.

At lowest order in fields $a_0$ is weakly gauge invariant under the
free gauge transformations. To see this,
differentiate \(\gamma a_0+\delta a_1+d j=0\) in the gauge ghost
using the variational derivative. The result is a sum of the full equations of motion and their
derivatives with local coefficients. We need to show that its first
nonvanishing term is a sum of the \emph{free} equations and their
derivatives.
Write the sum as $\delta B$. If $B$ starts at a lower field order
than the sum,
its lowest term is an ordinary positive-antifield
\(\delta_{\rm free}\)-cycle. Exactness of the free Koszul--Tate
resolution removes it by a nonlinear \(\delta\)-exact subtraction.
Iterating to the required order gives the free relation.

The quadratic identities first remove all weight-\(w\) changes to
the assumed asymptotic kinetic data. Suppose all scattering amplitudes of the deformation vanish.
Once we have removed the lower vertices, the next amplitude comes
entirely from the first remaining contact interaction. The polynomial identity gives
\(a_0=E_i^{\rm free}F^i+dJ\) at that order. The canonical generator
\(\int\Phi_i^* F^i\) removes it and introduces only higher-field-order
corrections. The iteration converges formally at fixed weight.
The local generators contain finitely many derivatives at each
order and are background Lorentz equivariant.

A remaining solution of ghost number zero with \(a_0=0\) begins with
positive antifield number and positive pure ghost number.
Its lowest antifield equation is \(\delta a_k+d b=0\).
The pure ghost number counts ghosts without the negative
contribution from antifields. For positive pure ghost number the
vanishing of
\(H_k(\delta\mid d)\) then makes it exact
\cite[Theorems 5.4 and 6.1]{BarnichBrandtHenneaux1995I}.
Taking an Euler derivative in a ghost cancels the divergence
and gives an ordinary positive-antifield Koszul--Tate cycle.
The primitive of each derivative reconstructs that of \(a_k\)
by rescaling the ghosts. This argument includes the full
three-form reducibility tower and does not assert vanishing
of pure-ghost-zero characteristic cohomology
\cite{HenneauxKnaepenSchomblond1997}. Performing it at each
total polynomial degree, where the antifield number is bounded,
removes all remaining changes of the transformations and their
algebra order by order.

To spell out the scattering induction, take an action insertion
with $n$ fields, the lowest order left after these changes. An ordinary tree vertex
of valence $m\ge3$ adds $m-2$ external legs, so no exchange
can occur at $n$ points. Canonical shifts by nonlinear local
terms preserve tree amplitudes because an Euler insertion
cancels the propagator on an internal edge against the induced
vertex change and an external inverse propagator kills the wave.
The linear shifts of Appendix~\ref{app:locality} have positive derivative weight
and vanish on physical polarizations modulo gauge by transversality,
tracelessness and the null or Dirac equation. With the asymptotic
charges fixed, conservation of the classical Noether charges on
incoming and outgoing free data gives the linear Ward sum on that
first insertion. Equivalently vary tree scattering under a constant
supersymmetry parameter and differentiate once in the coupling.
The term from varying the one-particle action is zero by the fixed
representation hypothesis. At three points we use the local identity of Appendix~\ref{app:cubic} directly.
We can therefore apply the three-point argument and the bounds
on contact amplitudes successively, including to the difference of two
classes with equal four-point data. This avoids dividing by any
kinematic invariant in the local quotient.

We have thus obtained
\[
 \dim\mathcal D_w=0\quad(3\leq w\leq7),\qquad
 \dim\mathcal D_8\leq 1 .
\]
In particular a deformation whose first vertex contains
gravitini cannot escape the four-graviton test.

\section{Existence and normalization}
\label{sec:existence}
To saturate the upper bound it suffices to find one interaction
which cannot be removed by a local field redefinition. We will
detect it by integrating the source in the three-form equation
over a compact eight-manifold. We use the following convention for the Pontryagin
classes, with the trace taken in the vector representation,
\[
 X_8=(p_1^2-4p_2)/192
     =[\operatorname{tr}R^4-(\operatorname{tr}R^2)^2/4]
        /[192(2\pi)^4].
\]
Fivebrane anomaly cancellation requires the coupling
$C_3\wedge X_8$~\cite{DuffLiuMinasian1995}. This coupling implies
that curvature itself carries membrane charge. When compactified on an
eight-manifold $Y$, this gives a membrane tadpole proportional
to $\int_Y X_8$ \cite{VafaWitten1995,BeckerBecker1996, SethiVafaWitten1996}.
There is a subtlety in using this integral. A field redefinition
in a coordinate patch need not be a tensor. Before applying
Stokes' theorem we have to show that the form we wish to integrate
is globally defined.

\subsection{Constructing the invariant in superspace}
Under a local supersymmetry transformation the integral of a
closed eleven-form in superspace changes by a surface term.
The natural starting point $C_3\wedge X_8$ is not closed in
superspace. Its exterior derivative is the twelve-form
$W_{12}=G_4\wedge X_8$, which can have nonzero components with
spinor indices. We therefore look for a second eleven-form
$K_{11}$, built from field strengths and curvatures, with the
same exterior derivative~\cite{HoweTsimpis2003,SoueresTsimpis2017}.
The difference $C_3\wedge X_8-K_{11}$ will then give the action.

We work in the undeformed superspace of 11-d SUGRA. Write a
component with $p$ vector indices and $q$ spinor indices as a $(p,q)$ form. A useful
way to keep track of the symmetric spinor indices is to contract
each of them with the same commuting spinor $\lambda$. The
dimension-zero torsion in the exterior derivative replaces one
vector index by two spinor indices. In this notation the corresponding
operator $\tau$ contracts a vector index with one of the eleven
quadratic polynomials \(q_a=\lambda^{\mathsf T}C\Gamma_a\lambda\).
This is the Koszul differential for these polynomials.
We will need two facts. A polynomial vanishing whenever all
$q_a$ vanish is a sum of multiples of the $q_a$. Also, for
$p\geq3$ every $\tau$-closed component is $\tau$-exact. The
first fact lets us start the construction of $K_{11}$ and the
second lets us continue it.

The equations $q_a=0$ are the eleven-dimensional pure spinor
constraints. Their solutions form a cone of complex dimension
23 in the space of 32-component spinors. Thus eleven equations impose only
nine independent conditions at a generic point.
Let $I$ be the ideal generated by the $q_a$, so that $f\in I$
means that we can write $f=\sum_a q_a f^a$ with polynomial
coefficients $f^a$.

Suppose $f$ vanishes on the pure spinor cone. Hilbert's
Nullstellensatz tells us that some positive power of $f$ belongs
to $I$. We need $f$ itself to belong to $I$. The distinction
matters even for a single equation. For example, $x$ vanishes
whenever $x^2=0$, but $x$ is not a polynomial multiple of $x^2$.
An ideal for which $f^N\in I$ implies $f\in I$ is called radical,
and the corresponding space is called reduced.

Away from the origin the pure spinor cone is irreducible and
reduced \cite[Corollaries 4 and 10]{Movshev2011}. We still
have to exclude a contribution confined to the origin. This
follows from the resolution of the pure spinor ring~\cite[Appendix A]{Movshev2011}.
We can also see it directly.

Write $x_0,\ldots,x_{31}$ for the components of $\lambda$ in
the basis of Appendix~\ref{app:superspace}, with $x_0$ the
coefficient of the vacuum $|00000\rangle$. Since the cone is
reduced on the patch $x_0\ne0$, we can write $f=\sum_a q_a f^a$
there if we allow powers of $x_0$ in the denominators of the $f^a$.
Clearing denominators gives $x_0^k f\in I$ for some $k$. Can we
cancel the factors of $x_0$?

For this purpose we compute a Gr\"obner basis for $I$. This is
a set of generators for which polynomial division gives a unique
remainder. A polynomial belongs to $I$ precisely when its
remainder vanishes. To work with rational coefficients we replace
each pair $q_{2j},q_{2j+1}$ by $q_{2j}\pm i q_{2j+1}$ for
$j=0,\ldots,4$ and retain $q_{10}$. In this basis an overall
rescaling of each quadratic makes all its coefficients rational.
The program \texttt{saturation.py} in the electronic supplement
computes the basis in graded reverse lexicographic order with
$x_1>\cdots>x_{31}>x_0$. The largest monomial of each basis
polynomial in this order is its leading monomial. At fixed total
degree, putting $x_0$ last gives precedence to the lowest power
of $x_0$. We find that none of the 119 leading monomials contains
$x_0$.

To see why this suffices, let $r$ be the remainder of $f$.
No monomial in $r$ is divisible by any of the leading monomials.
Multiplying by $x_0$ cannot change this since none of the divisors
contains $x_0$. The remainder of $x_0^k f$ is therefore $x_0^k r$.
Since this vanishes, $r=0$ and $f\in I$. This proves the first
statement. Together with irreducibility it also shows that $I$
is prime.

The vanishing of $H_\tau^{p,q}$ for $p\geq3$ follows from
the work of Movshev, Schwarz and Xu and of
Brandt~\cite{MovshevSchwarzXu2012,Brandt2013}. We give a short
argument here. What matters is the difference between the number
of constraints and the codimension of the cone,
$11-9=2$. Choose nine generic linear combinations $h_1,\ldots,h_9$
of the $q_a$. Each cuts the dimension down by one. Indeed, until
we reach codimension nine, every component of maximal dimension
is too large to lie in the pure spinor cone. A generic combination
therefore does not vanish identically on any such component.

We now use the Cohen--Macaulay property of the polynomial ring.
In our case this means that since the nine homogeneous equations
cut out a set of codimension nine, they form a regular sequence.
Explicitly, if $h_j f=0$ modulo $h_1,\ldots,h_{j-1}$, then $f=0$
modulo the same equations.

This cancellation explains why the Koszul complex for the first
nine equations is exact at positive vector degree. Add the equations
one at a time. If the first $j-1$ leave cohomology only at degree
zero, it consists of polynomials modulo $h_1,\ldots,h_{j-1}$.
Adding the $j$th vector index gives a second copy of this space
in degree one, which the differential maps to degree zero by
multiplication by $h_j$. This map has no kernel, so again only
degree zero survives.

Complete the nine combinations to a basis of the eleven constraints.
In a $\tau$-closed form with $p\ge3$ vector indices, consider the
terms with the largest number of indices in the last two directions.
The part of $\tau$ involving $h_1,\ldots,h_9$ must annihilate these
terms, since the other two contractions lower this number.
Since the vector indices are antisymmetric, at least $p-2>0$ of
them lie in the first nine directions. By exactness we can therefore
remove these terms by subtracting a
$\tau$-exact form. This introduces only terms with fewer indices
in the last two directions. Repeating the argument gives
$H_\tau^{p,q}=0$ for $p\ge3$.

We now check the component $X_{0,8}$ with eight spinor indices.
We use the orientation and torsion conventions of Sou\`eres and
Tsimpis~\cite[App.~E, Eq.~(E.1)]{SoueresTsimpis2017}. Contracting the
two spinor indices of the curvature with $\lambda$ gives
\[
 {\cal R}_{ab}(\lambda,G)=\frac{i}{6}
 \left[(\lambda^{\mathsf T}C\Gamma^{cd}\lambda)G_{cdab}
      +\frac{1}{24}
       (\lambda^{\mathsf T}C\Gamma_{ab}{}^{cdef}\lambda)G_{cdef}\right].
\]
The accompanying exact Clifford calculation takes the spinor
\(\lambda_0=|00000\rangle+|11100\rangle\) in a five-digit
Pauli realization. There \(q=0\), the Jacobian of \(q\) has
rank nine and the \(\operatorname{Spin}(11,\mathbb C)\) orbit tangent
has rank 23. Hence its orbit is open in the cone. The exact map from
330 independent flux components to the skew curvature at \(\lambda_0\)
has rank 29. On that full image, expanding the two quartics gives
\(4\operatorname{tr}{\cal R}^4-(\operatorname{tr}{\cal R}^2)^2=0\)
coefficient by coefficient. We obtain the image by exact column reduction before expanding.
There are 224 nonzero monomials in the first trace.
Since the orbit is dense and the calculation is Lorentz covariant,
the polynomial vanishes for every $\lambda$ satisfying $q_a=0$.
The first fact above now gives \(X_{0,8}=\tau H_{1,6}\).
Here the coefficients are polynomials in independent flux variables,
so the ideal test applies to each coefficient. It uses all independent
flux directions in the rank-29 image.

Since \(G_{0,4}=G_{1,3}=0\) and \(\tau G_{2,2}=0\), the first
step in the recursion gives \(K_{3,8}=G_{2,2}H_{1,6}\)~\cite[Sec.~4.2]{SoueresTsimpis2017}. Write $W=W_{12}$. If $W-dK_{\le p}$ vanishes in all components
with fewer than $p$ vector indices, closure of $W$
gives \(\tau (W-dK_{\le p})_{p,12-p}=0\). For \(3\le p\le10\)
take its algebraic \(\tau\)-preimage as \(K_{p+1,10-p}\).
At \(p=11\) the corresponding image is zero, since the preimage
would have negative odd degree. This proves \(dK_{11}=W\).

At each step we need a right inverse of $\tau$ on its image.
For a component $Y$ in this image we can take
\[
 H=\tau^\dagger(\tau\tau^\dagger)^{-1}Y,\qquad \tau H=Y,
\]
where the inverse is restricted to the image of $\tau$. We take
the adjoint using an inner product invariant under the compact
form of the spin group. The resulting map is equivariant under
the complexified group, and we can average it with its complex
conjugate to preserve the reality conditions. At fixed $(p,q)$
we have only inverted a constant matrix acting on the vector and
spinor indices. No inverse spacetime derivatives enter the
construction of $K_{11}$.

We must also know that the construction works on every solution
of the two-derivative component equations. Inferring component equations
from superspace constraints would only give one direction of this
correspondence. In Appendix~\ref{app:superspace} we construct the
superforms from the undeformed component gauge algebra, retaining
the gravitino equation. A local supersymmetry variation of the
component fields, obtained by setting the odd superspace coordinates
to zero, is induced by a superdiffeomorphism with compensating
Lorentz and potential gauge transformations.

Thus $C_3X_8-K_{11}$ is closed in superspace when the leading
equations of motion hold. By Cartan's formula its pullback to
spacetime then varies by a total derivative. Written in terms
of component fields, the same expression defines a local
Lagrangian off shell. The tensorial contribution depends on \(C_3\) through \(G_4\)
and its derivatives. Expanding in fields, we use the antifield-zero
isomorphism to extend this action to a first-order solution of
the BV master equation~\cite[Theorem 6.1]{BarnichBrandtHenneaux1995I}.

To see what this means, vary the action with $s_0$. Apart from
a total derivative the result is proportional to the leading
equations of motion, with coefficients linear in the ghosts.
We can cancel it by adding a term linear in the field antifields,
since $\delta$ acting on each antifield gives the corresponding
equation of motion. This term gives the correction to the gauge
transformations. At each subsequent order nilpotence makes the
uncancelled term $\delta$-closed modulo a divergence. Its pure
ghost number is positive, so the argument of
Section~\ref{sec:removal} lets us remove it. This procedure
includes the terms required by closure of the algebra on shell.
Here the leading superspace constraints are used as differential
identities modulo the two-derivative equations of motion. We use their
spinor derivatives in the same sense. The coefficient modules are vector spaces over the
ground field for the algebraic torsion complex. The construction
uses undeformed superspace. The corrected
field-strength and torsion constraints constitute a different problem.

\subsection{Can a field redefinition remove the three-form coupling?}
\label{sec:Euler-obstruction}
Consider any regular local action with bosonic part
\(I=\beta\int C_3X_8+\int L_{\mathrm{inv}}(g,G,\nabla G,\ldots)\)
of weight eight, where \(L_{\mathrm{inv}}\) is tensorial and
\(\beta\ne0\). At \(C_3=\psi=0\) on a Ricci-flat metric \(g\), its
variation with respect to $C_3$ gives the source $\beta X_8+dM_7$.
Here $M_7$ is the coefficient of $\delta G_4$ in the variation of
$L_{\mathrm{inv}}$, after integrating by parts. The sign follows by integrating
\(d\delta C_3\wedge M_7\) by parts. Suppose a local change of fields $Q^i$ could remove $I$. Then
$I=\int E_iQ^i$ up to a total derivative, where $E_i$ are the
two-derivative equations of motion. Differentiate this equality
with respect to $C_3$ on the same background. The terms from varying \(Q^i\) multiply
the leading equations of motion, which vanish. The mixed metric--form and
gravitino--form Hessians vanish there, since the stress tensor
starts with \(G^2\) and the fermion terms are at least quadratic
in fermions. The form Hessian is \(-d*_gd\), self-adjoint in the
form action pairing. Consequently the local four-form $F=-dQ^C[g,0,0]$, of weight seven, satisfies
\begin{equation}
 dF=0,\qquad d(*_gF)=\beta X_8(g)+dM_7(g).
 \label{eq:both-maxwell}
\end{equation}

The field redefinition $Q^C$ need not transform as a three-form.
We cannot yet assume that $F$ is globally defined and integrate
the second equation over a compact eight-manifold. The key point
is that any failure of $F$ to transform as a four-form must
satisfy the source-free Maxwell equations. We will show that the only
solution that is a local linear differential expression in an
arbitrary vector field $\xi$ is zero.

Let $g(t)=\eta+O(t)$ be a formal Ricci-flat metric. Under an
infinitesimal coordinate transformation generated by $t\xi$,
the variation of $F$ induced by the change in the metric differs
from the Lie derivative of $F$ by
\[
 U=DF_g[\mathcal L_{t\xi}g]-\mathcal L_{t\xi}F .
\]
Varying \eqref{eq:both-maxwell} and subtracting its Lie derivative
gives $dU=d(*_gU)=0$, since the source and the Hodge star transform
covariantly. By locality, $U/t=L_g(\xi)$ is a finite-order linear
differential operator acting on $\xi$. Since $\xi$ is arbitrary,
the wave equation $(d\delta_g+\delta_gd)L_g=0$ holds as an
operator identity, where $\delta_g$ is the adjoint of $d$.

To see the importance of this distinction, replace each derivative
in the highest-order terms by a momentum $p$. The wave operator
then multiplies the highest-order part of $L_g$ by the scalar
$\pm g^{-1}(p,p)$. The product must vanish for \emph{all} momenta,
including those off the light cone. It follows that the
highest-order part of $L_g$ vanishes, since $g^{-1}(p,p)$ is a
nonzero polynomial in $p$ with coefficients in $\mathbb R[[t]]$
at each point. Repeating the argument at each lower order gives
$L_g=0$.

To integrate this result for a formal map \(f_t=\mathrm{id}+O(t)\), follow
the pullbacks along \(\mathrm{id}+u(f_t-\mathrm{id})\),
\(0\le u\le1\). The infinitesimal generator is \(O(t)\) along
this path, so the inverse-pulled-back \(F\) is constant coefficientwise.
Background Poincar\'e equivariance covers coordinate changes starting
at a Poincar\'e isometry.

For a smooth Ricci-flat \(g\), take oriented, time-oriented coordinates
\(x\) normalized by \(g(0)=\eta\) at a point. To compute
\(F^{\mathrm{aff}}(g)(0)\), set the undifferentiated metric
perturbation in \(F\) to zero at the origin. Each surviving
term has seven derivatives in all, with at least one acting on
each factor of the perturbation. Only finitely many terms can
therefore contribute. The Taylor series of
\(g_t(x)=g(tx)\) is formally Ricci-flat because
\(g_t=t^{-2}D_t^*g\), with \(D_t(x)=tx\). By the chain rule,
taking \(k\) derivatives of \(g(tx)\) at the origin gives
\(t^k\) times the same derivatives of \(g\) at the origin.
It follows that \(F(g_t)(0)=t^7 F^{\mathrm{aff}}(g)(0)\).
Between two normalized charts \(y=f(x)\) the scaled change is
\(f_t(x)=f(tx)/t\), with Lorentz zeroth term and
\(Df_t(0)=Df(0)\). Apply formal covariance and compare order
seven. This proves that the finite evaluations form a smooth
global four-form.

For the derivative identity at the center of a fixed normalized
chart, choose at each nearby \(z\) an affine frame normalization
of \(g_t(z)\) starting at a translation. Its linear part
can be chosen formally by the square root near the identity,
or as the Taylor series of a smooth orthonormal normalization.
Covariance then identifies \(F(g_t)(z)\) with
\(F^{\mathrm{aff}}(g_t)(z)=t^7F^{\mathrm{aff}}(g)(tz)\) in the
fixed basis. This identity holds coefficientwise as a function
of \(z\). The star uses \(g(tz)\) and an exterior derivative
adds one power of \(t\). Taking order eight in
\eqref{eq:both-maxwell} gives
\begin{equation}
 \beta X_8(g)=d\left(*_g F^{\mathrm{aff}}(g)-M_7(g)\right)
 \label{eq:natural-primitive}
\end{equation}
on every such metric. At each point we need only the metric
and its derivatives up to finite order. The argument does not
require the expansion in fields to converge.

On \(\mathbb R^{1,2}\times K3\times K3\) with a Ricci-flat product
metric, the normalized four-classes \(a,b\) of
the factors obey \(p_1=-48(a+b)\), \(p_2=2304ab\) and
\(a^2=b^2=0\). Therefore \(\int X_8=-24\) on the compact
eight-cycle with its complex orientation
\cite{VafaWitten1995,SethiVafaWitten1996}.
Equation \eqref{eq:natural-primitive} would give zero by Stokes'
theorem. We have used the product only to test a consequence of a putative
local field redefinition. We have not assumed that the zero-flux
product solves the corrected equations. A gravitational
Chern--Simons seven-form gives a local primitive of $X_8$, but we
would need the \emph{same} $F$ to solve both equations in
\eqref{eq:both-maxwell}.

The closed eleven-form constructed above has $\beta\ne0$. It
therefore gives a nontrivial deformation. Together with the upper
bound in Section~\ref{sec:unique} this gives
$H^{0,11}_{\mathrm{loc}}(s_0\mid d)|_{w=8}\cong\mathbb R$.
Its four-graviton amplitude must be nonzero, since otherwise its
first nonvanishing amplitude would be one of the supervertices
we have excluded. This proves the theorem.

\subsection{Relative normalization}
\label{sec:normalization}
With the momenta in a four-plane, we write the eight-derivative
amplitude for four gravitons of helicities $(-2,-2,+2,+2)$ as
$b_4\langle12\rangle^4[34]^4$.\footnote{In four dimensions we factor
each null momentum as $p_i=\lambda_i\tilde\lambda_i^{T}$. The brackets
are $\langle ij\rangle=\det(\lambda_i,\lambda_j)$ and
$[ij]=\det(\tilde\lambda_i,\tilde\lambda_j)$.
For an introduction see \cite[Chap.~2]{ElvangHuang2015}.}
We denote the coefficient of $t_8t_8R^4$ by $c$.

The four-graviton amplitude cannot measure $\beta$ directly.
The interaction $C_3\wedge X_8$ first contributes at five points,
with one three-form and four gravitons. Supersymmetry relates
this amplitude to another component of the same superamplitude
with four gravitons and a scalar. This scalar describes a change
in the volume of the seven directions orthogonal to the momentum
four-plane. In the soft limit, inserting the scalar amounts to
varying the four-graviton amplitude with respect to this volume.
This fixes the normalization of the five-point component in terms
of $b_4$. The relative sign of $\beta$ and $b_4$ depends on the
orientation and the sign of the cubic three-form interaction.
In the conventions of
Appendix~\ref{app:normalization} we obtain
\begin{equation}
 b_4=96c=-\frac{\beta}{768(2\pi)^4}.
 \label{eq:ratio}
\end{equation}
This fixes one ratio. An absolute normalization requires matching to M-theory.

\subsection{The curvature term missed by four gravitons}
\label{sec:curvature}

The product $K3\times K3$ that we used to prove existence gives
us more information. It allows us to compute a term in
the action which is invisible in four-graviton scattering.
This is the familiar $\epsilon_{11}\epsilon_{11}R^4$ term.
It is proportional to the eight-dimensional Euler density
continued to eleven dimensions, also called the fourth Lovelock
scalar. We use the normalization
\[
 L_4=2^{-4}\delta^{a_1\ldots a_8}_{b_1\ldots b_8}
 R^{b_1b_2}{}_{a_1a_2}\cdots R^{b_7b_8}{}_{a_7a_8},
\]
where the delta is a determinant. With four linearized curvatures
the antisymmetrization includes all four momenta. Their sum
vanishes. On $K3\times K3$, on the other hand, the integral
of this density measures the Euler number.

The relation between the Euler density and the parity-odd
three-form coupling was discussed by Tseytlin \cite{Tseytlin2000}.
We will determine the relative coefficient directly on a product
of two $K3$ surfaces.

Let us first explain why this is the only missing term. Consider the covariant eleven-form $K_{11}$ constructed above. Its coefficients contain
at least four factors of the supergravity field strengths, the
gravitino curl, the curvature or their covariant derivatives.
Indeed $X_8$ starts with four such factors, the torsion inverses
are constant maps, and covariant differentiation preserves this
lower bound. At $G=\psi=0$ only curvature and its derivatives
survive at $\theta=0$. At weight eight this leaves exactly four
curvatures, with no derivatives. We can replace each by its Weyl
part on the lowest-order Ricci-flat equations.

There are seven scalar contractions of four Weyl tensors in
eleven dimensions. Six independent combinations are measured
by four gravitons. We give the count and a choice of six
measurements in Appendix~\ref{app:curvature}. With the normalization
\eqref{eq:ratio}, the four-point amplitude is reproduced by
$t_8t_8R^4/96$ in units of $b_4$. Thus the pure curvature part
of the density in these units is
\[
 \mathcal L_{R^4}=\frac{1}{96}t_8t_8 R^4+\alpha L_4
 \qquad (R_{ab}=0).
\]
It remains to determine $\alpha$.

Return to $\mathbb R^{1,2}\times K3_A\times K3_B$ with the
Ricci-flat product metric and zero flux. Choose a parallel
commuting spinor $\epsilon$. The useful component of
$dK_{11}=G_4 X_8$ has ten vector and two spinor indices.
Ordinarily we would need the spinor derivative of $K_{10,1}$
to extract $K_{11,0}$ from this equation. Contract both spinor
indices with $\epsilon$. At $\theta=0$ this derivative acts
by a preserved supersymmetry. Indeed the boson variations are
proportional to the gravitino, while the gravitino variation
reduces to $\nabla_m\epsilon=0$. The same holds for the
covariant derivatives of these fields. The vector derivative
of $K_{9,2}$ also drops out. On a pure metric background,
$K_{9,2}|_{\theta=0}$ vanishes since its weight is $8-2/2=7$ and four
curvatures already have weight eight. The remaining torsion terms
proportional to the flux or the gravitino curl vanish as well.

Write $X_8=c_X Q_8$ with $c_X=1/[192(2\pi)^4]$, and
$K_{11,0}|=c_X k\,{\rm vol}_{11}$, where the vertical bar denotes
evaluation at $\theta=0$. Define
\[
 v^a=\bar\epsilon\Gamma^a\epsilon,\qquad
 \omega=\tfrac12\bar\epsilon\Gamma_{ab}\epsilon\,E^a\wedge E^b .
\]
In the conventions of Appendix~\ref{app:superspace}, setting
$P=2\epsilon$ in the two-spinor terms gives
$(DE^a)_{0,2}=-iv^a/2$ and $\mathcal G_{2,2}=i\omega/2$.
The relative sign is fixed by the cancellation of the
gravitino bilinear in the pullback of $\mathcal G$. We obtain
\begin{equation}
 -k\,\iota_v{\rm vol}_{11}=\omega\wedge Q_8 .
 \label{eq:parallel-spinor}
\end{equation}
Only the external part of $\omega$ contributes. With the complex
orientations on the two $K3$ factors, their curvatures are
anti-self-dual. On each factor the product of its four orthonormal
gamma matrices acts on the parallel spinor as $-1$. In our conventions
$\Gamma_0\cdots\Gamma_{10}=1$~\cite[App.~A]{Michishita2016}.
It follows that $\Gamma_{012}\epsilon=\epsilon$ and hence
$\omega_{\rm ext}=\iota_v{\rm vol}_3$. Taking a nonzero
Majorana spinor gives $v^0\ne0$, so
\[
 k\,{\rm vol}_8=-Q_8.
\]

Let $N_A=R_{abcd}R^{abcd}$ on $K3_A$ and similarly for $B$.
Anti-self-duality gives $\operatorname{tr}R_A^2=N_A{\rm vol}_A/2$.
The single trace $\operatorname{tr}R^4$ vanishes since each
block is four-dimensional. Only the cross term in the square
of the trace contributes, giving $k=N_A N_B/8$.
The tensor term in the closed form is $-\beta K_{11}$, so
\eqref{eq:ratio} gives $\mathcal L_{R^4}=4k$. On the same product,
\[
 L_4=6N_A N_B,\qquad t_8t_8 R^4=24N_A N_B .
\]
The first identity follows by distributing two curvatures on
each factor in the Euler density. For the second, $t_8$ vanishes
on four anti-self-dual matrices in a single four-plane. On two
matrices in each plane only the product of traces survives,
giving a factor $(-2)^2$ for each of the six assignments.
It follows that
\[
 \left(\frac14+6\alpha\right)N_A N_B=\frac12 N_A N_B .
\]
The integral of $N_A N_B$ is nonzero, so $\alpha=1/24$. Thus
\begin{equation}
 \boxed{\displaystyle \mathcal L_{R^4}=\frac{t_8t_8 R^4+4 L_4}{96}}\ .
 \label{eq:curvature}
\end{equation}
This argument fixes the pure metric polynomial in the indicated
covariant representative, modulo Ricci terms. A general divergence
can change a local density. On the product the internal integral
also removes divergences of globally defined covariant currents.
We have used a solution of the leading equations throughout.

\subsection{Is there a second invariant?}

How much of the ambiguity in the curvature terms survives when
we turn on the four-form? In the Noether analysis of Hyakutake
and Ogushi, two combinations survived the variations they considered
\cite{HyakutakeOgushi2006}. Hyakutake included a restricted set of
variations linear in the flux and fixed the relative curvature
couplings while constraining the $R^3G^2$ terms
\cite[Sec.~4]{Hyakutake}. The restriction on variations involving
derivatives of the flux matters when extending this calculation.
Coimbra and Minasian also found two structures using a
generalization of the Lichnerowicz formula \cite{CoimbraMinasian2017}. They set $G=0$ in computing
the higher-derivative terms. Whether both structures extend to
invariants for general flux is precisely the issue here.

The changes in the supersymmetry transformations and algebra
associated with $R^4$ were studied by Peeters, Vanhove and
Westerberg \cite{PeetersVanhoveWesterberg2000}. Cederwall, Gran,
Nilsson and Tsimpis analyzed the superspace Bianchi identities
to first order in a deformation of the dimension-zero torsion
\cite{CederwallEtAl2004}. By testing the entire quartic polynomial
in the flux we include the Lorentz representation with Dynkin
labels $(03002)$ left open in \cite[Secs.~4.2 and 5]{SoueresTsimpis2017}.

The spinorial analysis of Howe and Tsimpis motivates a question
about superspace constraints~\cite{HoweTsimpis2003}. The action
principle of Sou\`eres and Tsimpis raises a distinct question
about action classes~\cite[Sec.~4]{SoueresTsimpis2017}.
A candidate involving corrected superfields need not itself
supply a regular composite in the ordinary leading fields.
Consider the additional candidate proposed by Sou\`eres and
Tsimpis~\cite[Eq.~(4.15) of v2]{SoueresTsimpis2017}. It involves
\[
 G_4^{(1)}\wedge
 \left(\tfrac12 G_4^{(0)}\wedge C_3^{(0)}+G_7^{(0)}\right),
\]
where the superscript counts orders in the correction.
Suppose the corrected fields can be written as regular local
expressions in the fields of 11-d SUGRA. Set $C_3$ and the gravitino
to zero, leaving the metric arbitrary. Both $G_4^{(0)}$ and
$G_7^{(0)}$ then vanish in the pullback to spacetime, so the
displayed interaction has no purely gravitational term.

Could this interaction nevertheless contribute to graviton
scattering through an exchange diagram? At first order we insert
the correction just once. Since all external particles are
gravitons, every three-form or gravitino line coming out of the
insertion must be internal. Follow one such line to an ordinary
two-derivative vertex. There must be at least one more three-form
or gravitino line at that vertex. Indeed, the only terms involving $C_3$ in
\eqref{eq:two-derivative-action} are quadratic or cubic in $C_3$,
and fermions occur in pairs. In particular, the Pauli coupling
contains one four-form and two gravitini.

To see the obstruction, erase the graviton lines and keep only
the three-form and gravitino lines and their endpoints. Since the
original diagram was a tree, the remaining lines form a collection
of trees, or a forest. Each tree containing a line has at least
two leaves, vertices at which only one line ends. To find two
such leaves, take the endpoints of a longest path in the tree.
Only the insertion can be a leaf, and there is only one insertion. Thus no such
exchange diagram exists.

The four-graviton tree amplitude of the correction therefore
vanishes. To apply Theorem~\ref{thm:classification} we must also
know that the correction defines a supersymmetric deformation.
Write $S^{(0)}$ for the two-derivative action and $S^{(1)}$ for
the proposed eight-derivative invariant, including fermions.
For each gauge symmetry, including local supersymmetry, we require
\[
 \delta^{(0)}S^{(1)}+\delta^{(1)}S^{(0)}=0
\]
up to a surface term. We allow a local correction $\delta^{(1)}$
to the transformations. Since the second term vanishes on the
leading equations of motion, the first must vanish there as well.
This is the sense in which $S^{(1)}$ must be weakly invariant.
Under these assumptions $S^{(1)}$ has the same four-graviton
amplitude as the zero deformation. The theorem then tells us that
we can remove $S^{(1)}$ by a local field redefinition up to a
total derivative.

The anomaly expression in Eq.~(4.9) of the same preprint is
different. It contains an explicit $C_3\wedge X_8$. With nonzero
coefficient and a regular tensorial remainder, the integral
over $K3\times K3$ in Section~\ref{sec:Euler-obstruction} rules
out a field redefinition that removes it. If it also had a vanishing pure
metric restriction and were weakly invariant, the preceding tree
argument would imply triviality. These conditions cannot all hold
for a local deformation of 11-d SUGRA. If an expression is
invariant only after imposing additional or modified equations
of motion, the first-order argument above does not apply.

\section{The bosonic eight-derivative action}
\label{sec:action}
\subsection{Conventions and choice of fields}

How can we read off the coefficient of a particular contraction of
eight four-form field strengths from scattering? The eight-particle
amplitude receives contributions from interactions with fewer
fields, even when all the external particles are three-forms.
We have to subtract these contributions in the same field variables
in which we write the $G^8$ terms. For example, the lowest-order
Einstein equation trades a Ricci tensor for two powers of $G$.
A choice of fields for the $R^4$ terms already affects the flux
couplings.

We know from Section~\ref{sec:existence} that there is a local
supersymmetric interaction with the prescribed four-graviton
amplitude. How do we know that we have found its bosonic terms?
To appeal to uniqueness we would first have to show that
the action reconstructed from scattering admits a supersymmetric
completion.

We can turn the argument around. Start with the closed
eleven-form $C_3\wedge X_8-K_{11}$ and leave the coefficients
in the bosonic part of $K_{11}$ unknown. Its tensor structure tells us which
interactions we have to measure. Its locality tells us where
the tree amplitudes can have poles. We will use these two facts
to obtain a system of linear equations for the coefficients
and show that it has just one solution.

We use the quartic normalization of \eqref{eq:ratio}. Our conventions are
$g=\eta+h$, mostly plus, $G=dC$, $\partial\mapsto ip$ with incoming
covectors, and $[\nabla_a,\nabla_b]v^c=R^c{}_{dab}v^d$. The leading
form terms are $-G\wedge *G/2-C\wedge G\wedge G/6$. Write
\begin{align}
 S_8&=\beta\int C\wedge X_8+b_4\int {\rm vol}_{11}\,{\cal L},\nonumber\\
 {\cal L}&=\frac{t_8t_8R^4+4L_4}{96}+F_{4,5}
 +\sum_{s,j}a_{sj}O_{sj}+\sum_{j=0}^{171}r_jH_j
 +\sum_{j=0}^{259}z_jZ_j+\sum_{j=0}^{146}d_jD_j .
 \label{eq:action}
\end{align}
For the first term in $\mathcal L$ we have chosen the Riemann
tensor in \eqref{eq:curvature}. Replacing it by the Weyl tensor
would change the flux terms through the Einstein equation.

The term $F_{4,5}$ contains the covariantized four-field
interactions involving $G$ and the remaining interactions that
start at five fields, including $R^3G^2$. Each is a covariant
expression, so its expansion in metric fluctuations contains
vertices with arbitrarily many gravitons. The three sets of $O$ have field contents
$R^2G^4,RG^5\nabla,G^6\nabla^2$, respectively. The last three
sets have contents $RG^6,G^7\nabla,G^8$. The notation specifies
total derivative counts. The tensor contractions and the order of
derivatives are part of the definition of the coefficients.

There have been several approaches to determining the flux couplings.
Rajaraman proposed obtaining them by lifting an eight-dimensional
superspace expression \cite[Secs.~6 and 7]{Rajaraman2005}. At four
points Peeters, Plefka and Stern used the eleven-dimensional
superparticle to determine terms of the form $R^2(\nabla G)^2$
and $(\nabla G)^4$ \cite{PPS}. For a recent comparison with type IIA
amplitudes including Ramond--Ramond states see
\cite{AggarwalEtAl2025}. At five points Liu and Minasian proposed
$R^3G^2$ couplings by lifting one-loop type IIA interactions
\cite[Sec.~6]{LiuMinasian2013BField}.

It is important here to distinguish two contributions to the
type IIA effective action. Liu and Minasian also computed the
tree-level $H^2R^3$ terms, where $H$ is the field strength of the
NS--NS two-form \cite{LiuMinasian2019}. More recently,
Herderschee, Ivo, Lin and Wang obtained the complete bosonic
tree-level correction in both type IIA and type IIB \cite{HILW}.
Their type IIA result comes from the nonzero winding sectors of
a one-loop calculation on a circle. The local eleven-dimensional
interaction we seek instead reduces to a one-loop coupling in
type IIA.

\subsection{Counting the interactions}

Suppose we have matched the interactions through order $n-1$
in the fields. What can we learn from an $n$-particle experiment?
All exchange diagrams at this order are already fixed. We only
have to determine the first term in the difference between the
two actions.

There is a useful choice of fields in which this term is a
polynomial in the linearized curvatures, four-form field
strengths and their derivatives. We call such a term a strict
vertex. To see why this choice is possible, first set aside
$C_3\wedge X_8$ and the quartic Lovelock density, whose
coefficients we fixed in Section~\ref{sec:existence}. The
remaining bosonic terms in the eleven-form can be written
as contractions of $R$, $G$ and their covariant derivatives,
up to the leading equations of motion and a total derivative.
In a product of $n$ such factors the term with $n$ fields
uses the linear part of every factor.

The important point is that we can preserve this form of the
answer as we match successive amplitudes. For example, to
remove a free Ricci tensor we use the full Einstein equation.
The stress tensor then gives an interaction with two factors
of $G$ in place of one curvature. This changes the subtraction at the next
order, but the new interaction is again
a contraction of the same tensors. We give the general argument
in Appendix~\ref{app:lift}.

To count these vertices we take the term with the fewest fields
in each interaction and replace derivatives by momenta. Terms
proportional to a free equation of motion or to the total momentum
are equivalent to zero. For a related count in eleven dimensions
see \cite{Garousi}. Henning, Lu, Melia and Murayama discuss how
the equations of motion and integration by parts enter the general
correspondence between local operators and polynomial scattering
amplitudes \cite{HenningEtAl2017}.

Let $h$ be the number of curvature tensors
and $n-h$ the number of field strengths. The counts at weight
eight are as follows. We derive them in Appendix~\ref{app:counting}.

\begin{center}
\begin{tabular}{crrrrr}
\toprule
$n$ & $h=3$ & $h=2$ & $h=1$ & $h=0$ & total\\
\midrule
5&30&42&147&72&291\\
6& &120&237&348&705\\
7& & &172&260&432\\
8& & & &147&147\\
\bottomrule
\end{tabular}
\end{center}

The count gives the number of independent couplings that a
set of experiments must distinguish. A separate calculation
is needed to show that the experiments actually do so. In
particular, we use momenta in a four-plane, keeping the
eleven-dimensional polarizations. From six particles on, a
generic set of conserved momenta need no longer lie in such
a plane. A tensor involving the determinant of the matrix
of scalar products of five momenta, for example, would vanish
identically on a four-plane. Such an interaction could escape all
our measurements.

There is a simple way to exclude this possibility for a given
space of vertices. Evaluate a basis of the eleven-dimensional
space on the chosen waves. If a minor has rank equal to the
count in the table, the restriction to those waves is injective.
At six points, for example, the three sets of $151$, $253$ and
$381$ measurements have ranks $120$, $237$ and $348$ over the
rationals. We give the minors for the last two rows below.
The same test at five points gives ranks $30$, $42$, $147$
and $72$ in the order of the first row. Here it is essential
to have fixed the Lovelock coupling separately. Its four-graviton
vertex vanishes on conserved momenta, but the full interaction
contributes at five points.

\subsection{Subtracting the lower-point contributions}

There is a simple way to sum all tree diagrams with one insertion
of $S_8$. Solve the two-derivative equations with the prescribed
incoming waves and call the solution $\Phi_0$. The first-order
correction to the on-shell action is just $S_8[\Phi_0]$. The change
in the solution multiplies the variation of the two-derivative
action, which vanishes at fixed boundary data.

Multiply each incoming wave by a commuting variable $t_i$ with $t_i^2=0$.
The coefficient of $\prod_i t_i$ in $S_8[\Phi_0]$ then gives
the sum of the contact and exchange diagrams with one insertion. For instance, write $q_I=\sum_{i\in I}p_i$
for a subset of external legs $I$. Write $F_I$ for the coefficient
of $\prod_{i\in I}t_i$ in the four-form field strength, stripping
a factor of $i$ for each external potential. Let $V_I$ collect lower-order corrections from the
inverse metrics and measure in the Maxwell equation and $J_I$ be
the dual of the sum of $F_A\wedge F_B$ over unordered bipartitions
of $I$. In the real split frame with the signed dual fixed by
the Chern--Simons equation the recursion is
\[
 F_I=-\frac{q_I\wedge(\iota_{q_I} V_I+J_I)}{q_I^2}.
\]
Indeed $q_I\wedge F_I=0$, and $\iota_{q_I}J_I=0$ by the lower
Bianchi identities, giving $\iota_{q_I}(F_I+V_I)+J_I=0$.
One solves the Einstein equation in harmonic gauge at the same
order. In a vertex with at least four fields no factor needs more
than $n-3$ external waves. This procedure keeps the connections
in ordered derivatives as well as all contractions with the
perturbed metric.

Consider eight external three-forms. In a seven-field vertex
one factor must absorb a pair of external waves. In $RG^6$ this
is the curvature, since no external particle is a graviton.
The pair sources the metric through its stress tensor. In
$G^7\nabla$ the pair sources a three-form through the
Chern--Simons interaction. It can enter any one of the seven
field strengths. If the derivative acts on that factor it brings
down the \emph{sum} of the two momenta. Both effects contribute
to an experiment designed to measure $G^8$.

\subsection{The amplitude input}
\label{sec:amplitude-input}

We next determine the amplitudes of the invariant without
expanding the closed eleven-form in components.
We take complex massless momenta in a four-dimensional subspace
and compute tree amplitudes with the state normalization of
Appendix~\ref{app:normalization}. At a simple pole the residue
of the correction is a sum over physical intermediate states,
\[
 \sum_s\left(
 {\cal A}^{(8)}_L(s){\cal A}^{(2)}_R(s^\vee)
 +{\cal A}^{(2)}_L(s){\cal A}^{(8)}_R(s^\vee)\right).
\]
The superscript counts derivatives and $s^\vee$ denotes the
dual state with the momentum reversed, including the sign of
the graded pairing. Both terms follow by expanding the product
of the two amplitudes to first order in the correction. At
seven points, for example,
a channel with three external particles on one side and four
on the other requires both a corrected four-point amplitude
sewn to an ordinary five-point amplitude and the reverse
placement of the correction. Individual components can project out one
of these terms.

Which other singularities could enter this calculation?
In a tree diagram of a local theory the only denominators,
apart from those in the external polarizations, come from
propagators. We can change the reference spinors in the
polarizations whenever a denominator vanishes. Gauge invariance
makes the answers agree where both choices are regular. Thus
we know the possible poles of the amplitude before we attempt
to reconstruct it. In a two-particle channel we must include
both complex branches, $\langle ij\rangle=0$ and $[ij]=0$.

To see which components are fixed by factorization we use the
four-dimensional on-shell superspace of Appendix~\ref{app:kinematics}.
Each particle carries eight Grassmann variables $\eta_i^A$.
We call the index $A$ a flavor and denote the total Grassmann
degree by $D$. Let the two columns of $L$ be the two components
of the angle spinors, arranged by particle, and define $R$
similarly for the square spinors. Momentum conservation gives
$R^tL=0$. Complete the
columns of $L$ to a basis $(L_1,L_2,X)$ of $\ker R^t$. For each flavor, the two multiplicative
supercharges require the two Grassmann factors associated with
$L_1,L_2$. The other supercharges act by contraction with the
columns of $R$, so the remaining factors can be chosen from
the columns of $X$.

Shift $L_1\mapsto L_1+zX_j$. All channel invariants are affine
in $z$. The behavior at infinity determines which components
we can compute from their residues. At momentum weight $w$ the
angle bracket degree is $a=w/2+(D-4n)/4$, by homogeneity and
little group weight. Pulling a factor of $z$ out of the shifted
column gives $z^a$ and replaces that column by $X_j+L_1/z$.
For a generic shift none of the propagators is on shell at
this last configuration as $z\to\infty$.

Suppose the component we want contains $X_j$ in $k_j$ of the
eight flavors. In each of the other flavors the projection
annihilates $X_j$ in the compulsory factor $X_j+L_1/z$.
We gain a power of $1/z$ each time. Thus
\begin{equation}
 {\cal A}_{k_j}(z)=O(z^{a-8+k_j}).
 \label{eq:shift-bound}
\end{equation}
For $k_j<8-a$ the amplitude vanishes at infinity and Cauchy's
theorem determines its value at zero from the lower amplitudes
at the poles. We justify the choice of shift and explain how
to combine different projections in Appendix~\ref{app:shifts}.

What can escape all these measurements? Consider the difference
of two local tree amplitudes with the same residues. Once the
poles cancel, each component is polynomial in the spinors.
For a nonzero component we therefore need $k_j\geq8-a$ for
every $j$ in every generic basis. At weight eight there are
$n-4$ columns in $X$ and $\sum_j k_j=D-16$. Hence
\[
 D-16\geq(n-4)(8-a),\qquad a=4-n+D/4,
\]
which gives $D\geq4n$. Interchanging angle and square spinors
and Fourier transforming the Grassmann variables replaces $D$
by $8n-D$, so $D\leq4n$. Equality requires four copies of each
column in every basis. Adding one column to another must leave
the result invariant since all terms with changed occupation
numbers vanish. Rescaling a column by $t$ multiplies it by
$t^4$. Thus a change of basis $X\to XU$ acts on the remaining
local term by $(\det U)^4$.

At seven points the degree-24 amplitude is therefore fixed
by its residues. At degree 28 there can also be a local term.
The corresponding degree at eight points is 32. The Ward identities
for momenta in a four-plane allow this freedom, even though
Section~\ref{sec:unique} rules out an independent eleven-dimensional
supervertex at either multiplicity.

We can measure this freedom by scattering four gravitons and
$n-4$ scalars in the theory reduced on a seven-torus. For
identical scalars of a suitable polarization there are no
pole terms. The two negative and two positive helicity
gravitons already use all eight powers of momentum, leaving
a constant times $\langle12\rangle^4[34]^4$. We can determine
the constant by taking the scalar momenta to zero.

We use the amplitudes through six points, including the first
two scalar derivatives of the four-graviton coupling. At seven
and eight points the same reasoning predicts two cubic and
three quartic scalar coefficients, as we explain in
Appendix~\ref{app:scalar}. There is an interesting test of
this prediction. We can leave all five coefficients free and
ask whether the existence of an eleven-dimensional action
fixes them.

\subsection{An exact linear system}
\label{sec:system}

Collect the amplitudes in a vector $Y$. Let $B$ denote the
contribution of the interactions through six factors, evaluated
on the ordinary solution as described above. The split between $B$ and the remaining terms depends
on the choice of fields. Put
$c=(r,z,d)^t$ in the notation of \eqref{eq:action}. For external
particles $hC^6$, $C^7$ and $C^8$ we have
\begin{equation}
 \begin{pmatrix}
 Y_{hC^6}-B_{hC^6}\\
 Y_{C^7}-B_{C^7}\\
 Y_{C^8}-B_{C^8}
 \end{pmatrix}
 =
 \begin{pmatrix}
 E&0&0\\
 0&O&0\\
 M_r&M_z&X
 \end{pmatrix}
 \begin{pmatrix}r\\ z\\ d\end{pmatrix}.
 \label{eq:triangular}
\end{equation}
At seven points $RG^6$ requires a graviton while $G^7\nabla$
requires seven three-forms. At eight points a pair of three-forms can source a graviton
in the first vertex or a three-form in the second. These two
contributions give $M_r$ and $M_z$, respectively. In particular,
changing the seven-point coefficients changes what we would
infer for $G^8$ from exactly the same eight-particle amplitude.

Write $H$ for the matrix in \eqref{eq:triangular}. To separate
the scalar input, write $Y=P+T\alpha$, where $P$ includes the
pole terms and the contributions fixed by the lower amplitudes.
The five columns of $T$ are the changes of the amplitude obtained
by varying the five scalar coefficients. These are coefficients
in the reduced amplitudes. There are no extra operators in
\eqref{eq:action}. For example, sewing a degree-28 local term
at seven points to an ordinary three-point amplitude gives
degree $28+8-8$ or $28+16-8$. Neither contributes to the degrees
16 and 32 used for the eight-point measurements in
\eqref{eq:triangular}. The seven-point coefficients still enter
the last row through $M_r$ and $M_z$.

Our equations now take the form
\begin{equation}
 Hc-T\alpha=b,\qquad b=P-B .
 \label{eq:simultaneous}
\end{equation}
We know that these equations have a solution. After matching
through six fields, expand the remaining seven-field interaction
of the invariant in our basis for $RG^6$ and $G^7\nabla$.
Subtract the full covariant interactions with these coefficients,
including their contributions to eight-particle scattering.
The remaining eight-field term is a linear combination of the
$G^8$ contractions. These three sets of coefficients and the
five local scalar coefficients of the same invariant solve
\eqref{eq:simultaneous}. We have yet to show they are unique.

There are $172+260+147=579$ unknown eleven-dimensional couplings
and five scalar coefficients. We first choose 172, 260 and 147 measurements, respectively, of
the three types in \eqref{eq:triangular}. Denote this selection by a
subscript 0. In the order given in the electronic supplement the
determinants of $E_0,O_0,X_0$ are $711700,488559,791229$ modulo
$1000003$. All denominators are invertible at this prime. A nonzero determinant modulo this prime proves that the
corresponding rational determinant is nonzero. We have therefore
found as many independent measurements as there are couplings
in each of the three sectors.
For these strict vertices the restriction of the momenta to a
four-plane therefore loses no information.

For any $\alpha$ these measurements give
$c=H_0^{-1}(b_0+T_0\alpha)$. Take five more measurements,
denoted by a subscript 1. Eliminating the eleven-dimensional
couplings gives just five equations,
\begin{equation}
 (T_1-H_1H_0^{-1}T_0)\alpha=H_1H_0^{-1}b_0-b_1 .
 \label{eq:five}
\end{equation}
The determinant on the left is $250013$ modulo the same prime.
Solving over the rationals gives
\[
 \alpha=(0,1,1,1,1)^t
\]
in the basis of Appendix~\ref{app:scalar}. In particular, the
relative coefficients obtained by differentiating the
four-graviton coupling are recovered from the requirement
that the amplitudes come from a common action.

This calculation determines all $579$ entries of $c$. It also
completes the comparison with the eleven-form. A ninth factor
of curvature or field strength would require at least nine
derivatives. We have therefore matched the entire bosonic action
up to a local change of fields and a total derivative, including
the terms with arbitrarily many gravitons.

For example, $d_{122}=-41/43008$, $d_{130}=157/71680$ and
$d_{146}=11/2240$. We evaluated the lower interactions for
each of the $470$ seven-particle and $188$ eight-particle
configurations. The $74$ equations left out of the solution
are satisfied exactly. They include $26$ amplitudes with one
graviton and seven three-forms and eight with two gravitons
and six three-forms. In both cases the direct $G^8$ vertex
is absent. These measurements test the lower interactions
and the way the seven-field vertices enter at the next order.

There is a limitation to this check which is easy to miss.
Suppose we made an error in just one eight-particle amplitude
used in the solution. Let $e_j$ select its row in $X_0$. A unit
error can be absorbed by the change
\[
             \delta d=X_0^{-1}e_j
\]
if the other measurements annihilate this vector. For one of
our configurations, called \texttt{probe4} in the data, this
happens for every other measurement, including all 74 tests.
Yet $130$ of the $147$ coefficients of $G^8$ change. This
observation suggests how to choose a much more sensitive
experiment. We describe it in Section~\ref{sec:experiment}.

\subsection{Reading the couplings}
\label{sec:tables}
The \href{https://github.com/savsethi/M-theory-eight-derivative-action}{electronic supplement}
includes exact rational coefficients, a sector index and a
standalone reader. The index includes zero entries and grouped
formulas. Its length therefore differs from the number of independent
contact interactions. The records with prefixes \texttt{R7}, \texttt{C7} and
\texttt{G8} give $r_j,z_j,d_j$ in \eqref{eq:action}, respectively.

Consider the first entry of the $R^2G^4$ table. In the units of
$\mathcal L$ it contributes
\[
 -\frac{17}{9216}
 (R_{abcd}R^{abcd})(G_{efgh}G^{efgh})^2 .
\]
The record \texttt{R2G4\_000} in
\href{https://github.com/savsethi/M-theory-eight-derivative-action/blob/3f62332850783f320bfd5dea06cacd1448708711/action/couplings.jsonl#L332}{\texttt{action/couplings.jsonl}}
pairs the tensor list \texttt{RRGGGG} with the six index strings
\[
 \texttt{abcd},\quad\texttt{abcd},\quad
 \texttt{efgh},\quad\texttt{efgh},\quad
 \texttt{ijkl},\quad\texttt{ijkl}.
\]
All slots are lower and each repeated letter calls for an inverse
metric. Thus the two repeated flux contractions are unrestricted
sums. In particular, no extra factor of $(4!)^{-2}$ appears.
Derivative indices precede tensor indices, outermost first.

The Python module \texttt{action/read.py} uses only the standard
library. Given the fields and their covariant derivatives at a
point, it returns the contribution of each entry to the integrand
of $S_8$ in units of $b_4\,{\rm vol}_{11}$. The sum already
includes the $C\wedge X_8$ coupling. For example, take
$R_{1212}=G_{1234}=1$ and set the other independent components
to zero in an orthonormal frame. The program
\texttt{examples/mixed.py} evaluates the term above and gives
$-17\times 4\times 24^2/9216=-17/4$. The other two examples
evaluate the density on a single curved two-plane and on the
electric backgrounds of Section~\ref{sec:checks}.

The program \texttt{solve.py} in the directory
\texttt{amplitudes/reconstruction} solves \eqref{eq:simultaneous}
from tabulated responses and amplitudes. The program
\texttt{scattering.py} computes the amplitude in
Section~\ref{sec:experiment} without using these tables.

\section{Scattering amplitudes and flux backgrounds}
\label{sec:checks}
\subsection{Eight external three-forms}

\label{sec:experiment}

How well can an independent amplitude test the $G^8$ couplings?
Consider the error in one of the amplitudes used to fix the $G^8$ couplings  in
Section~\ref{sec:system}. It changes 130 coefficients and passes
all 74 checks. Evaluate the 147 contractions of $G^8$ on a new
set of external waves and collect the results in a row $x$.
The corresponding error in the new amplitude is
\[
                    \delta Y=xX_0^{-1}e_j .
\]
We can therefore choose the polarizations before computing a
single exchange diagram. It is useful to take a superposition
of a polarization with all three indices in the seven directions
transverse to the momentum four-plane and one with a single index
in that plane. We call the seven transverse directions internal. This gives several measurements with the same channel
invariants.

Here is an explicit example. Number the legs from 0 to 7.
We give the covectors in a real split frame with negative
directions 0 and 2. Multiplying component 2 by $i$ returns
us to the mostly plus convention. Put
\[
 \begin{split}
 p_j&=(-c_j-jd_j,\,d_j+jc_j,\,d_j-jc_j,\,c_j-jd_j),\\
 q_j&=(-d_j,\,c_j,\,-c_j,\,-d_j).
 \end{split}
\]
Both covectors are null and $p_j\cdot q_j=0$. The following
table specifies the momenta and the three-form potentials.
Each entry in the last column lists the three factors of a
potential in wedge order, with $a$ standing for the internal unit covector
$e^a$ and $\widehat a$ for $e^a+q_j$.
\begin{center}
\begin{tabular}{crrl}
\toprule
$j$&$c_j$&$d_j$&$C_j$\\
\midrule
0&$-4$& 3 & $4,5,\widehat6$\\
1&$-2$& 1 & $\widehat7,8,9$\\
2& 2 & 1 & $4,\widehat7,10$\\
3& 2 &$-2$& $5,8,\widehat{10}$\\
4&$-1$&$-1$& $6,\widehat9,10$\\
5&$-1$&$-4$& $\widehat4,5,7$\\
6& 27 &$-13$& $4,6,\widehat8$\\
7&$-23$& 15 & $5,\widehat9,10$\\
\bottomrule
\end{tabular}
\end{center}
One can check that $\sum p_j=0$ and that none of the 119
distinct factorization channels is on a pole.

Expanding the polarizations gives $2^8$ terms. Only four can
contribute. With eight external potentials the amplitude is
even under a reflection of any internal axis, since the
reflection is accompanied by $C\mapsto-C$. Each internal
index must therefore occur an even number of times.
For example, the index 6 occurs three times and can be
removed only on leg 0. The index 7 can be removed on
either leg 1 or leg 2. Continuing in this way gives the
four sets $I$ in the table below, where $j\in I$ means
that we take $q_j$ on leg $j$.

In four dimensions a purely internal three-form gives a scalar
of Grassmann degree four. A three-form with one index in the
momentum four-plane gives a vector. Our choice of $q_j$ selects
its positive helicity, of degree two. Each surviving term thus
has degree $4\times4+4\times2=24$. There is no eight-point
local ambiguity of this degree. Nor can the seven-point local term of degree 28
contribute. The second derivative of the four-graviton
coupling with respect to the scalars does contribute. It enters
through two successive three-point attachments to the six-point
amplitude. In the channels which separate three or four legs
from the others we need two degree-16 amplitudes, with the
correction on either side of the pole.

The table gives the two terms in the factorization calculation,
in units of $b_4$ with the common gravitational coupling stripped
off. We have separated the terms proportional to the Hessian of
the four-graviton coupling from the remaining pole terms. The last column was calculated
separately by evaluating \eqref{eq:action} on the ordinary
tree solution.
\begin{center}
\small\setlength{\tabcolsep}{4pt}
\begin{tabular}{crrr}
\toprule
$I$ & Other poles & Scalar Hessian & Action\\
\midrule
$\{0,1,4,6\}$ & $1772361345024/5$ & $11966832588376/15$ & $17283916623448/15$\\
$\{0,2,4,6\}$ & $10668611294464/125$ & $124465805488208/375$ & $6258865574864/15$\\
$\{0,1,6,7\}$ & $-36668649976$ & $-14288355667648/315$ & $-25838980410088/315$\\
$\{0,2,6,7\}$ & $-145958301365424/875$ & $-510659833790632/1125$ & $-977648709764648/1575$\\
\bottomrule
\end{tabular}
\end{center}
The two calculations agree over the rationals for each
polarization separately.
Adding the four terms gives
\begin{equation}
             \frac{\mathcal A^{(8)}_8}{b_4}
                  =\frac{195021217001096}{225}.
 \label{eq:eightprediction}
\end{equation}
The shift $xX_0^{-1}e_j$ is nonzero for each term and for
their sum. This experiment would have detected the error in \texttt{probe4}
even if all 74 unused equations had been satisfied.
Both calculations use the same normalization of the external
states and the lower amplitudes. The calculation is detailed in \texttt{amplitudes/reconstruction}.

For comparison we also give an example in degree 32, where
the scalar quartic contributes. Start with the configuration
\texttt{s10} of the electronic supplement and add $5(1,-2,1)$
to the first square-spinor components of the first three legs.
The shift is orthogonal to both columns of angle spinors, so
momentum is conserved. At this additional point the two calculations give
$954275$ modulo $1000033$. The files \texttt{amplitudes/input.json}
and \texttt{amplitudes/results.json} include this point and the
thirteen original degree-32 examples. The comparison with our
action on this additional point is a finite-field check.

\subsection{Freund--Rubin solutions}

The Freund--Rubin solutions give a simple check involving all
powers of the undifferentiated flux. Both the curvature and the
flux are covariantly constant, so terms with explicit covariant
derivatives vanish. On $\mathrm{AdS}_4\times S^7$ we take sectional
curvatures $-4$ and $1$, respectively, and $G=6\,\mathrm{vol}_{\mathrm{AdS}_4}$.
The metric contribution to $\mathcal L$ is $87894$. The $R^3G^2$,
$R^2G^4$, $RG^6$ and $G^8$ terms contribute a total of $-4950$,
giving $\mathcal L=82944$. The magnetic solution
$\mathrm{AdS}_7\times S^4$ with sectional curvatures $-1$ and $4$
and $G=6\,\mathrm{vol}_{S^4}$ gives the same result.

\subsection{Parallel electric flux}

Consider now the local product
\[
 {\rm AdS}_2\times\Sigma_1\times\Sigma_2\times\Sigma_3\times S^3,
 \qquad G=6\,{\rm vol}_2\wedge\sum_{i=1}^3 q_i\omega_i .
\]
The $\Sigma_i$ are oriented constant curvature surfaces with
unit area forms $\omega_i$. For the general problem of symmetric
solutions see \cite{FOF,Wulff}. Here every flux component contains
the Lorentzian two-plane. Define the contractions
\[
 u=\frac{1}{4!}G_{abcd}G^{abcd},\qquad
 K_{ab}=\frac{1}{3!}G_{acde}G_b{}^{cde}.
\]

Put $x_i=q_i^2$, $A=\sum_i x_i>0$, $B=\sum_{i<j} x_ix_j$ and
$D=x_1x_2x_3$. The four-form is covariantly constant and $G\wedge G=0$. Its norm is $u=-36A$. On the first factor $K=-36A g$,
on $\Sigma_i$ it is $-36x_i g$, and on the sphere it vanishes.
Thus $R_{ab}=K_{ab}/2-u g_{ab}/6$ fixes the sectional curvatures
in order to be
\[
 -12A,\qquad 6A-18x_i,\qquad 3A .
\]
All Pontryagin forms vanish pointwise since in an orthonormal frame
each nonzero curvature two-form $R^a{}_b$ is proportional to
$e^a\wedge e^b$ with no sum on $a,b$.

The curvatures are quadratic in the $q_i$ and the flux is linear,
so each surviving term has degree eight in the $q_i$. Reflections
and permutations of the surfaces then make $\mathcal L$ a symmetric
quartic in the $x_i=q_i^2$. There are only four coefficients to compute.
For example let $k_a$ run over sectional planes,
counting the sphere three times. On these products
\[
 t_8t_8R^4=576\sum_a k_a^4+384\sum_{a<b} k_a^2k_b^2 .
\]
There is no cycle of four distinct indices inside one factor.
The equal-plane trace gives $24^2$ and the two-pair trace gives
$8^2$ for each of six orders. The Lovelock scalar is 384 times
the sum of products over sets of four disjoint planes.
We evaluate the flux contractions in the action at
$q=(1,0,0),(1,1,0),(1,2,0),(1,1,1)$. The evaluation matrix in
the indicated basis has determinant $-108$. We get
\begin{center}
\begin{tabular}{lrrrr}
\toprule
 & $A^4$ & $A^2 B$ & $B^2$ & $AD$\\
\midrule
Metric & 684126 & $-2216160$ & 1679616 & 279936\\
Flux, Eq.~(\ref{eq:action}) & 23490 & $-536544$ & 209952 & $-279936$\\
\midrule
Total & 707616 & $-2752704$ & 1889568 & 0\\
\bottomrule
\end{tabular}
\end{center}
As a check, $q=(1,2,3)$ gives $5283659808$ by direct evaluation.
The $AD$ term cancels. The answer takes the simple form
\begin{equation}
 \boxed{\mathcal L=7776(A^2-3B)(91A^2-81B)} .
 \label{eq:electric}
\end{equation}
For nonzero real flux the second factor is strictly positive, while
$A^2-3B=\tfrac12\sum_{i<j}(x_i-x_j)^2$. The correction to the
local density vanishes precisely when all three magnitudes are
equal. At this locus the six directions on the surfaces are flat.
This evaluation on a leading solution does not compute the
corrected equations, the relation between charges and flux parameters, or the backreaction.
In particular the zero in (\ref{eq:electric}) gives no argument
for protection at higher orders.

\section{Discussion}
\label{sec:discussion}

We began by asking how four-graviton scattering could possibly
tell us the answer to an experiment with eight external
three-forms. At first order the four-graviton amplitude fixes
the supersymmetric interaction up to field redefinitions and
total derivatives. There is no freedom to add a second invariant
which changes the eight-particle amplitude while leaving the
four-graviton amplitude alone. There is considerable freedom to
change the coefficient of an individual $G^8$ term. A change of
fields redistributes contributions between contact and exchange
diagrams.

Even in the pure gravity sector it takes some work to extract
the action from this statement. The double epsilon contraction
of four Riemann tensors drops out of the four-graviton amplitude.
On $K3\times K3$ it measures the Euler number. Supersymmetry
on this background gives its coefficient without requiring the
full component expansion of the closed eleven-form.

For the flux terms, a useful way to organize the calculation
is to leave the local scalar couplings at seven and eight
points undetermined. Five combinations of scattering
amplitudes eliminate the unknown eleven-dimensional couplings.
They recover the scalar dependence of the four-graviton
interaction. The resulting action then predicts, for example,
the amplitude \eqref{eq:eightprediction} in a sector where
none of these five local terms enters the factorization
calculation.

We did not have to compute the full bosonic component of
the closed eleven-form to make this comparison. Its locality
allowed us to determine the pole contributions from lower
amplitudes. Its dependence on the curvature and four-form
field strength allowed us to count what was left to measure
at each order. Together these facts show that a local change
of fields brings its bosonic action to the form
\eqref{eq:action}, up to a total derivative. It would be
interesting to compute this change of fields explicitly.

\vskip 0.4 in
\begin{samepage}
\noindent{\bf Note Added:} While we were completing this work, the interesting paper of
Bobev and Gautason appeared~\cite{BG}. They give an independent
construction of the bosonic eight-derivative action. We find
that a local nonlinear redefinition of the metric and the
three-form makes the two actions equivalent, up to a surface term. We give the explicit
field redefinition and the details of the comparison in a
\href{https://github.com/savsethi/M-theory-eight-derivative-action/blob/main/comparison/field-redefinition.pdf}{companion note}.
\par
\end{samepage}

\section*{Acknowledgements}

S.~S. is supported in part by NSF Grant No. PHY2412985. The author used OpenAI ChatGPT and Codex to assist with
manuscript editing, calculations and derivations.

\appendix
\addtocontents{toc}{\protect\Needspace{6\baselineskip}}
\newpage
\section{Low multiplicities and exceptional kinematics}
\label{app:kinematics}

\subsection{Why there is no new three-point amplitude}\label{app:cubic}
Real massless three-particle kinematics are exceptional. For example,
$p_1\wedge p_2$ vanishes on the real locus and need not vanish
on its complex counterpart. We need the cubic Ward identity on
the latter. It follows directly from the local Noether identity.
After removal of the quadratic insertion, take the supersymmetry
parameter constant and write $S^{(j)}_m$ for the part of the action
of field degree $m$ and deformation order $j$. Write $\delta^{(j)}_k$
for the variation of degree $k$ in the fields. At first order
the cubic identity, modulo a divergence, is
\[
 \delta^{(0)}_1 S^{(1)}_3+
 \delta^{(1)}_1 S^{(0)}_3+
 \delta^{(1)}_2 S^{(0)}_2=0 .
\]
There is no shift of the vacuum. The last term vanishes on three
free waves. The linear correction in the middle term acts trivially
on one-particle cohomology by hypothesis, so on a free wave it is
a gauge transformation. Its insertion in the ordinary cubic vanishes
by the lowest order gauge identity, again modulo the free equations.
The remaining term is the desired Ward sum. These are polynomial
identities and one can insert complex plane waves directly.

On generic cubic kinematics the independent momenta \(p_1,p_2\)
are null and mutually orthogonal. We can choose a basis in which
$\slsh p_1$ and $\slsh p_2$ act as two fermion creation operators
on the 32-component parameter spinor. Their common kernel consists
of the eight states in which both modes are occupied. There are
therefore $32-8=24$ independent total supercharges. They
anticommute and exhaust half of the $3\times16$ Clifford
generators on the three legs. Up to an overall coefficient
there is only one state annihilated by all 24 charges. The three-point
amplitude of 11-d SUGRA gives a nonzero solution. For instance,
the Einstein graviton component on a complex four-plane is
proportional to
\(\langle12\rangle^6/(\langle23\rangle^2\langle31\rangle^2)\).
It equals one in units of its coupling for angle spinors
\((1,0),(0,1),(-1,-1)\) and a common square spinor \((1,0)\)
\cite[Eq.~(10)]{BenincasaCachazo2007}.
By Witt's extension theorem a proper complex Lorentz
transformation relates any two such ordered pairs of momenta. The ratio of
any solution to the supergravity amplitude is therefore constant.
Since the orbit includes rescalings and the supergravity amplitude
has weight two, a solution of any other weight vanishes on this orbit.
Regularity extends vanishing to its collinear boundary.

\subsection{Five legs and the helicity projection}
\label{app:spinor-extension}
For momenta in a four-plane write the bispinor as
$\lambda_i\tilde\lambda_i^T$, and use angle and square brackets
for determinants of the respective spinor pairs. The two chiral
supercharges are multiplication by $\sum_i\lambda_i\eta_i^A$
and contraction by $\sum_i\tilde\lambda_i\partial_{\eta_i^A}$
for eight spinor labels $A$. Their cross anticommutator is total
momentum. This representation follows by decomposing the 32
spinors as $(2,8)+(\bar 2,8)$ and quotienting by the slash kernel
on each leg. The determinants for the two projections in
Section~\ref{sec:ward} now give the product
$\langle12\rangle^8[34]^8$. The vacuum and the filled state
have helicities $+2,-2$, respectively.
Thus the argument of \eqref{eq:ward} applies in this basis.

Helicity polarizations introduce denominators involving reference
spinors. We need to know that these denominators cancel for a
local gauge invariant amplitude, even at exceptional momenta.
For each nonzero momentum we can choose reference spinors so
that the denominators are nonzero in a neighborhood of that
momentum. Gauge invariance ensures that different choices give
the same answer wherever both are defined. What happens when
one of the momenta vanishes?

We use a standard extension theorem from algebraic geometry.
On a normal affine variety, a function regular away from a set of
complex codimension at least two extends uniquely to a regular
function everywhere. In our case this means that each component
can be written as a polynomial in the spinors, modulo momentum
conservation. We need to check both normality and the codimension
of the set we have omitted.

The two $2\times n$ matrices of spinors obey the four momentum
conservation equations $\Lambda\widetilde\Lambda^{T}=0$.
For $n\geq4$ the rank-two locus
of $\Lambda$ has dimension $4n-4$, rank one gives $3n-1$
and rank zero gives $2n$. The first is an irreducible bundle
over the full rank matrices, so the complete intersection is
irreducible. Singularities require both ranks at most one, of
dimension at most $2n+1$. This proves normality by the complete
intersection criterion. A momentum vanishes when either of its two
spinors vanishes. Setting one spinor to zero lowers the dimension
by at least two, as we see by repeating the count for $n-1$ legs
and leaving the other spinor free. The extension theorem now
applies. Projecting onto a definite little-group weight preserves
polynomiality.

At generic five points the momenta span a four-plane, and the
four selected gravitons can be the two ordinary helicities of
each sign in that plane. Their helicity weights require at least
sixteen four-dimensional spinors in a local polynomial
component, exhausting weight eight. The fifth state must be a
four-dimensional scalar, and the only allowed helicity polynomial
is a constant times $\langle12\rangle^4[34]^4$ for negative labels
1 and 2. It is independent of the fifth momentum and generically
nonzero in the soft limit unless its coefficient is zero.
Every such scalar comes from a physical metric or form polarization
(the two-form scalar can be represented by a bounded wave on a
fixed soft ray), and hence has at least one soft zero. This eliminates
all five-point components in \eqref{eq:ward}.

\subsection{Extension to arbitrary multiplicity}
At every weight below eight the four helicities already require
too many spinors. For weights through eight the argument of
Section~\ref{sec:soft} includes the moving three-form at six
points. For $9\le n\le12$ a hard graviton and three rescaled
gravitons give at least $n+2$ zeros. This uses the
unrestricted projection when there is no common transverse plane.
At $n\ge13$ use an all-line rescaling
$p_i(z)=(1-a_i z)p_i$ with $\sum_i a_i p_i=0$
\cite{CheungEtAl2016Soft}. On a dense open set every subset
omitting two labels spans the ambient space. For each omitted pair,
one may choose eleven independent nulls among the remaining
momenta with their total nonnull and split the negative total of
the remaining momenta into the two withheld nulls. The row
$e_i-e_j$ in leg space then cannot be in the momentum row span since
a corresponding spacetime covector would annihilate every
other momentum and hence be zero. A generic rescaling vector
therefore has distinct entries, and it may be made nonzero in
every entry using the common rescaling vector. Fixed physical
waves give $n>8$ soft zeros.

Why does vanishing for generic momenta suffice? We must check
that the on-shell conditions and momentum conservation do not
allow a separate branch confined to exceptional momenta. For
$n\ge4$, fix the first $n-2$ null momenta and denote their sum by
$P$. The last two momenta are then $q$ and $-P-q$. The space of
allowed $q$ for these fixed momenta is called the fibre. It is the
intersection of the null cone $q^2=0$ with the hyperplane
$2P\cdot q=-P^2$. For $P^2\ne0$ we can write
\[
 q=-\tfrac12 P+k,\qquad P\cdot k=0,\qquad k^2=-\tfrac14 P^2 .
\]
The last equation defines a smooth irreducible quadric of complex
dimension nine in the ten-dimensional space orthogonal to $P$.

For nonzero null $P$ the space of allowed $q$ still has dimension
nine. At $P=0$ it gains one dimension, but setting $P=0$ costs at
least ten dimensions in the choice of the first $n-2$ momenta.
Neither exceptional case can therefore supply a separate component
of the complete intersection. The variety is irreducible.

At three points $P=p_1$ is
always null. For $p_1\ne0$ the fibre is an irreducible quadric of
rank nine in $p_1^\perp$. It is smooth except when
$q$ is proportional to $p_1$. The zero slice gains one dimension over a
base locus of codimension ten. This also gives an integral
complete intersection. For
$4\le n\le12$ a real example with nondegenerate span of maximal rank is obtained by
taking $m=n-2$ momenta $e_0+e_i$, the penultimate one
$-m(m-1)(e_0-e_1)/(2(m+1))$, and the last fixed by conservation.
All nonzero-leg polarization quotients form regular bundles.
Vanishing on the dense open extends to exceptional nonzero
momenta, and includes real Lorentzian scattering. Polynomial
locality excludes a term supported only on an exceptional locus.

\subsection{Reconstructing a tree amplitude from its poles}
\label{app:shifts}

We give some details of the argument in
Section~\ref{sec:amplitude-input}. Take $n\geq5$ and write
$s_I=-p_I^2$ for the invariant of a partition into sets $I$
and $I^c$, each with at least two legs. In a covariant gauge
the free propagators have polynomial numerators over a single
power of $s_I$. The correction starts at four fields, and no
two internal lines of a tree give the same partition. On cutting
a line, longitudinal polarizations decouple from the two on-shell
amplitudes. The sum over the $44+84+128$ physical states amounts
to integrating over the eight Grassmann variables of the
intermediate particle. All internal momenta remain in the
four-plane.

\minorheading{Choosing the shift}

Can we move the poles one at a time and keep them away from
infinity? Write the spinors as two-component columns
$\lambda_i,\widetilde\lambda_i$ and put
$P_I=\sum_{i\in I}\lambda_i\widetilde\lambda_i^t$.
At a generic point shift $\lambda_i$ by $z c_i u$, with
$R^tc=0$. We can choose the angle basis so this shifts the
first column of $L$. Since the change of $P_I$ has rank at
most one, the determinant is affine in $z$, with
\[
 \frac{s'_I(0)}{s_I(0)}
 =\sum_{i\in I}c_i\widetilde\lambda_i^t P_I^{-1}u .
\]
If two such slopes agreed for every $c,u$, there would be
a single matrix $B$ with
\[
 \big(\chi_I(i)P_I^{-t}-\chi_J(i)P_J^{-t}-B\big)
 \widetilde\lambda_i=0
\]
for every $i$, since the annihilator of $\ker R^t$ is the
column space of $R$. Here $\chi_I$ denotes membership in
$I$. At least two labels have the same pair of memberships.
Their square spinors span, fixing $B$. For distinct partitions
there is a label differing in just one membership. Its equation
would require an invertible matrix to kill its spinor. The
same argument with one partition excludes an identically zero
slope. Thus a generic choice gives distinct finite roots and
nonzero rescaled masses at infinity.

\minorheading{Projecting the amplitude}

Choose $c=X_j$ and take rows dual to $(L_1,L_2,X)$. Under the
shift only the row dual to $X_j$ need change, by $-z$ times
the row dual to $L_1$. The latter is already present in each
flavor, so the extra term drops out of the exterior product.
The full projection is independent of $z$. At infinity use
the regular basis
\[
 (X_j+L_1/z,L_2,X_{i\ne j},L_1).
\]
Locality now gives the regularity used in \eqref{eq:shift-bound}.
For a negative exponent, let $N_I$ be the projected state sum
at the root $z_I$, with the propagator removed. Taking residues
of $\mathcal A_{k_j}(z)/z$ gives
\[
 \mathcal A_{k_j}(0)=\sum_I\frac{N_I(z_I)}{s_I(0)} .
\]
We evaluate the lower amplitudes at the shifted momenta.
Different choices of projection give compatible equations
because the tree of the invariant satisfies all of them.
On changing $X$ to $XU+LB$, the $LB$ term drops out against
the two compulsory factors. Thus we can express all projections
in a common basis. Coincident roots or a singular choice of
basis can be treated by continuation from regular choices.

\minorheading{The local ambiguity}

For fixed generic square spinors, the map
$v\mapsto\sum_{i\in I}v_i\widetilde\lambda_i$ from $\ker R^t$
onto $\mathbb C^2$ is surjective. We can realize any sum on
$I$ and its negative on $I^c$. Applied to the two independent
angle columns this gives a generic two by two determinant
for the cut. Its zero is simple, and the slope argument
separates distinct cuts. A divisor missed by fixing generic
square spinors would require the square spinors on one side
to have rank less than two. For $r$ labels this costs $r-1$
conditions, so only a pair can contribute. This is precisely
the second branch $[ij]=0$, seen by shifting the square spinors.
Once both sets of residues agree, the difference extends to
a polynomial by Appendix~\ref{app:spinor-extension}.

Finally let $d=n-4$. Why does the $(\det U)^4$ freedom in
Section~\ref{sec:amplitude-input} amount to a constant scalar
tensor? Each optional Grassmann variable has a flavor and a
column index. In their exterior algebra the two Young diagrams
are transposes, since symmetrizing one set of indices
antisymmetrizes the other. Thus the $d$ rows of length four
for the columns give four rows of length $d$ for the flavors,
with multiplicity one.

We can see this tensor directly. In four flavors take the
top exterior product of $\ker R^t$, normalized so its components
are the signed complementary square brackets. In the other
four take $L_1\wedge L_2$. Their product has weight eight and
is nonzero wherever both spinor matrices have rank two.
Its flavor transforms span the indicated irreducible
representation there. In particular we can extract its
coefficients locally by inverting a nonvanishing minor, even
on a physical cut. Rank loss has codimension at least two
for $n\geq5$. The coefficients therefore extend to polynomials
and, having degree zero, are constants. We determine them
using the scalar amplitudes of Appendix~\ref{app:scalar}.

This also explains how to do the calculation at fixed generic
momenta. Take the projections with negative exponent in
\eqref{eq:shift-bound} in different bases and include their
Fourier conjugates. A tensor missed by all these projections
obeys the two occupation bounds of
Section~\ref{sec:amplitude-input} at this point. Only the
rectangle just described survives. Its components are measured
by the four gravitons and identical scalars, since the powers
of decomposable scalars span the rectangle. Thus a finite set
of independent projections suffices. Wherever the corresponding
minor is nonzero, solving these equations gives the physical
amplitude. This is a rational identity on that open set, so
apparent poles from the choice of minor disappear on changing
to a regular basis.

\section{Local removal of vertices}
\label{app:locality}

A vertex that vanishes between physical states can often be
eliminated in a particular gauge by dividing by a component of
momentum. Such a division would give a nonlocal field redefinition.
We need to express the vertex as a sum of equations of motion and
a total derivative with \emph{polynomial} coefficients. We first
solve the problem at nonzero momentum, then show that taking
a momentum to zero cannot invalidate the result.

We use the BV complex and boundary conditions of
Section~\ref{sec:unique}. We impose the gauge identities in the
space of ordinary fields and their derivatives. This allows
interactions whose gauge variation is a total derivative.

\subsection{The free equations on one external leg}
\label{sec:one-leg-symbols}
Replacing derivatives by momenta turns each linearized equation
or gauge transformation into a polynomial matrix, its symbol.
For example, a local expression linear in a free massless scalar
takes the form $f(p)\phi(p)$ in momentum space, where $f$ is a
polynomial. Adding a multiple of the free equation of motion
replaces $f(p)$ by $f(p)+p^2g(p)$ for some polynomial $g$.
The inequivalent coefficients therefore form the quotient
$\mathbb C[p]/(p^2)$.

For a field with spin we have a list of coefficients, one for
each component of the field. We can add such lists and multiply
them by polynomials in $p$, so they form a module over
$\mathbb C[p]$. As in the scalar example, we identify two
expressions if their difference is a sum of free equations of
motion and their derivatives. We denote the resulting module
by $M_p$, the cokernel of the kinetic operator.

Write $q=p^2$. For nonzero momentum we use a fixed null \(k\) with \(t=p\cdot k\) invertible, and set
\(l=p/t-qk/(2t^2)\). Then \(p=tl+qk/(2t)\) and \(k\cdot l=1\).
The gauge slices \(h(k,\cdot)=0\), \(\iota_k C=0\), \(\psi(k)=0\)
split off the freely gauge-shifted directions. The remaining
Euler equations can be solved by operations with denominators
only powers of \(t\). We give the three reductions explicitly.
\begin{itemize}
\item With \(H=\sum_I h_{II}\) on the nine-dimensional space
orthogonal to $k$ and $l$, the
Einstein symbol gives \(E_{kk}=t^2H\), \(E_{kI}=-t^2h_{lI}\), and
\(E_{IJ}=qh_{IJ}-\delta_{IJ}(qH-t^2h_{ll})\).
The trace equations remove \(H,h_{ll}\), leaving
\(qh_{IJ}^{\mathrm{tf}}=0\) on 44 coordinates.
\item Writing \(C=k^\flat\wedge U+V\), the Euler symbol is
\(\iota_p(p^\flat\wedge C)=qV+(q/2)k^\flat\wedge U-t^2l^\flat\wedge U\).
It removes \(U\) and leaves \(qV=0\) on 84 coordinates.
\item Let \(\chi=\Gamma\cdot\psi\), \(\xi=p\cdot\psi\). The symbol
\(E_a=\slsh p\psi_a-p_a\chi+\Gamma_a(\slsh p\chi-\xi)\) has
\(\Gamma\cdot E=9(\slsh p\chi-\xi)\). The \(k\)-component of the
gamma-adjusted equation removes \(\chi\) and its gamma trace
removes \(\xi\). On the remaining transverse gamma-traceless
vector-spinors, \(\slsh p\) has two off-diagonal blocks proportional to \(t\)
and \(q/t\). One removes 128 coordinates and the other gives
128 coordinates annihilated by \(q\).
\end{itemize}
Consequently \(M_p\) on each chart is a free gauge-coordinate
summand and a free physical module over \(\mathbb C[p]/(q)\).
The transpose gauge symbol detects the free summand.

Globally the Einstein and gravitino symbol kernels equal their
irreducible gauge images. The charts establish this away from
\(p=0\), and the unique gauge preimages are polynomial because a
reduced rational denominator cannot be supported in codimension
eleven. For the three-form the kernel of the Euler symbol is
contained in the kernel of \(p^\flat\wedge\), first over the
fraction field and then over the polynomial ring. The two
reducibility maps and the gauge generator form the corresponding
part of the Koszul wedge complex of the eleven independent
momentum coordinates. Exactness identifies the Euler kernel and
the whole gauge tower.

A free resolution keeps track of the equations we have set to
zero, the identities among these equations and the relations
among the identities. For the three-form we can display all
these maps explicitly. Write $\Omega^r$ for the space of
$r$-forms with polynomial coefficients in $p$. We have
\[
 0\longrightarrow\Omega^0
 \xrightarrow{p^\flat\wedge}\Omega^1
 \xrightarrow{p^\flat\wedge}\Omega^2
 \xrightarrow{p^\flat\wedge}\Omega^3
 \xrightarrow{E}\Omega^3
 \longrightarrow M_p\longrightarrow 0 .
\]
Here $E$ is the free three-form kinetic operator. The map just
to its left gives the gauge transformation of the three-form.
The preceding two maps express the freedom to shift the two-form
gauge parameter by an exact form and the analogous freedom for
the one-form parameter. Each kernel is the image of the preceding
map. This gives a resolution of length four. For the graviton
and gravitino there are no such redundancies in the gauge
parameters and the resolutions have length two.

\subsection{Momentum conservation and vanishing external momenta}
For \(n\ge3\) let \(R=\mathbb C[p_1,\ldots,p_n]/(\sum_i p_i)\)
and \(M=\bigotimes_{i=1}^n M_{p_i}|_R\). In position space we impose
the free equations of motion and their derivatives and identify
densities that differ by a total derivative. The resulting space
of Fourier coefficients of polarized local densities is precisely
\(M\), since each divergence carries the total momentum. We show
that no nonzero element of \(M\) is supported entirely where one
or more momenta vanish.

To see what could go wrong, consider $\mathbb C[x]/(x)$. The
class of $1$ is nonzero, but multiplication by $x$ kills it.
If we allow division by $x$, we can write $1=x(1/x)$ and the
class disappears. A calculation restricted to $x\ne0$ would
therefore miss it. We must rule out the same possibility when
we divide by components of the external momenta.

Setting an independent momentum to zero imposes eleven conditions,
while the longest of our one-particle resolutions has length four.
The difference $11-4=7$ will give us a lower bound on the depth
for each such momentum. We must also account for the leg whose
momentum is fixed by conservation.

Here is the criterion we use. An associated prime of a module
is the annihilator of a nonzero element when that annihilator
is prime. A nonzero submodule supported on the exceptional locus
would have an associated prime there. We exclude this possibility
by showing that the depth is positive at each such prime. This
means that after localization we can find a polynomial in the
prime whose multiplication kills no nonzero element of the module.
Over a localized polynomial ring the Auslander--Buchsbaum formula
computes this depth as the height of the prime minus the projective
dimension $\operatorname{pd}$, the minimum length of a free
resolution.

Tensor the one-leg resolutions and restrict them to \(R\), to obtain
a free complex of length at most \(4n\) with degree-zero homology
\(M\). Where \(p_j\ne0\), eliminate \(p_j\) by conservation. For the
other independent variables their external product \(N\) is
resolved by the external tensor product over \(\mathbb C\).
In a local ring of a prime with \(k_0\) zero momenta and \(r_0\)
other null momenta among these \(n-1\) legs, the height is
at least \(11k_0+r_0\) and \(\operatorname{pd}N\le4k_0+r_0\).
Auslander--Buchsbaum excludes associated primes with any zero leg.
At all other points the chart decomposition shows that the
associated primes are generated by subsets of the independent
\(q_i\). The quadratic \(q_j=(\sum_{i\ne j}p_i)^2\) is in none of these ideals since
two independent nulls can have nonzero dot product even if the
other momenta are set to zero for this polynomial test.
The \(j\)th leg therefore adds no positive homology, since its
only nonfree block is a direct sum of \(R/(q_j)\).

Any positive homology is now finite length at the simultaneous
origin. If \(m>0\) is the highest such degree, the exact
tail gives \(\operatorname{pd}(F_m/\operatorname{im}d_{m+1})
\le4n-m\). This module has positive depth at the origin since
\(\dim R=11(n-1)>4n\). It cannot contain the finite-length
submodule \(H_m\). This gives an actual free resolution over \(R\).
At a prime with a vanishing momentum away from the origin the same local height bound
and \(\operatorname{pd}M\le4k_0+r_0+1\) give depth at least
\(7k_0-1>0\). At the origin the global bound also gives positive
depth. Thus no associated prime of \(M\) is supported where a momentum vanishes. At \(n=2\) the missing quadratic is the same as the
other leg's and this regular-sequence argument fails.

On a chart with no zero legs, differentiate the weak gauge
identity in the ghost on leg $i$ before using any mass-shell
equation for that leg. In momentum space this applies the
transpose gauge generator to the $i$th coefficient. Its target
is the unrestricted parameter module tensored with the Euler
quotients on all other legs, with total momentum zero. The
right side vanishes there since the Euler factor is necessarily
on a different leg. The map kills the physical block and has
a left inverse on the gauge-coordinate block by the slice above.
For the form use the transverse parameter complement to the
reducibility image on this chart. The splitting survives tensor
product and conservation. Intersecting these kernels for every
$i$ removes every summand with even one gauge factor. The remaining module is
the physical tensor on the simultaneous null shell. The quadric
fibre argument of Appendix~\ref{app:kinematics} also proves that the shell is an integral
complete intersection for \(n\ge3\). Indeed the last quadratic is
nonzero on the independent product. The generic fibre is integral
and generically smooth, including on the nonzero null slice at
\(n=3\). No smaller fibre stratum supports a component and the
complete intersection has no embedded components. As a check,
away from zero legs a relation among the differentials of the
null quadrics modulo conservation would give $a_i p_i=v$
for every leg with the same vector $v$. At noncollinear momenta
this forces $v=0$ and all $a_i=0$. Thus vanishing
on physical waves implies vanishing in the module away from
the soft strata. The depth computation extends it over all legs.
This proves a polynomial Euler and divergence identity.
At each derivative and field degree, reductivity of the Lorentz
representations gives an equivariant primitive, and taking the
real part preserves the real convention.

\subsection{Quadratic local identities}
\label{app:quadratic}

Consider a quadratic correction of weight \(w>2\). On a pure
gauge wave the free Euler operator vanishes for arbitrary \(p\).
The weak gauge identity therefore requires the bilinear to
vanish on a pair of pure gauge waves, even off shell. We show
that this condition suffices to remove the correction locally.

\minorheading{Bosons}
The two polarizations and the single independent momentum
cannot saturate an eleven-index epsilon tensor. With metric
contractions alone the \(hh\) and \(CC\) terms have even
momentum degree. A mixed term would have to contract at least
two indices of the three-form with the symmetric graviton or
at least two with copies of \(p\). Either contraction vanishes.
This excludes all odd weights in the bosonic quadratic action.

Let \(w=2m\), with \(m\ge2\), and set \(t_i=\operatorname{tr}h_i\),
\(v_i=p\cdot h_i\), \(u_i=p\cdot v_i\). The graviton bilinear has
structures
\[
 q^m(h_1:h_2,\ t_1t_2),\qquad
 q^{m-1}(v_1\cdot v_2,\ t_1u_2+t_2u_1),\qquad q^{m-2}u_1u_2.
\]
Their coefficients \(A,B,C,D,F\) obey
\(2A+C=0\), \(2A+4B+3C+8D+4F=0\) by substituting
\(h_i=p^\flat\otimes\xi_i+\xi_i\otimes p^\flat\).
A basis of this solution space consists of the Euler bilinears
\(q^{m-1}E_1:h_2\), \(q^{m-1}(\operatorname{tr}E_1)t_2\)
symmetrized, and \(q^{m-2}(\operatorname{tr}E_1)u_2\) symmetrized.
Indeed \(\operatorname{tr}E_i=9(u_i-qt_i)\) gives independent
\(A,B,F\) columns. For the form,
\(q^m C_1\cdot C_2\) and \(q^{m-1}(\iota_p C_1)\cdot(\iota_p C_2)\)
agree on two gauge waves. Their difference is
\(q^{m-1}E_1\cdot C_2\).

\minorheading{Gravitini}
A pair of gravitini has weight one, so the momentum degree
of its kernel \(K\) is \(d=w-1\geq2\). Write \(D=\slsh p\),
\(\chi=\Gamma\cdot\psi\) and \(\xi=p\cdot\psi\).
On the right leg the free Euler operator satisfies
\[
 D\chi-\xi=\tfrac19\Gamma\cdot E,\qquad
 D\psi_a-p_a\chi=E_a-\tfrac19\Gamma_a\Gamma\cdot E .
\]
Thus \(D^2\psi_a\equiv p_a\xi\), where \(\equiv\) denotes
equality modulo the free equations on this leg. This is the
step which needs two powers of momentum.

The most general Lorentz covariant kernel \(K_{ab}\) is a
linear combination of
\[
 \eta_{ab}D^d,\quad \Gamma_aD^d\Gamma_b,\quad
 p_aD^{d-1}\Gamma_b,\quad \Gamma_aD^{d-1}p_b,\quad
 p_ap_bD^{d-2}.
\]
To see this, first dualize any epsilon contraction using the
fact that the Clifford volume element is a scalar in eleven
dimensions. Apart from the free indices \(a,b\), an antisymmetric
gamma matrix can absorb at most one copy of \(p\).
Move \(\Gamma_a\) to the left and \(\Gamma_b\) to the right
using \(\{D,\Gamma_a\}=2p_a\) and replace \(q\) by \(D^2\).

Put \(Z=D^{d-2}\xi\). Acting on \(\psi\), the first, third
and fifth structures reduce to \(p_aZ\), and the other two
to \(\Gamma_a DZ\). Hence
\[
 (K\psi)_a\equiv A p_a Z+B\Gamma_a DZ .
\]
Set \(\psi_a=p_a\epsilon\) and contract the other leg with
\(p^a\). The condition on two gauge waves gives
\((A+B)q^2D^{d-2}\epsilon=0\) for arbitrary \(p,\epsilon\),
so \(A+B=0\). The surviving combination is itself an Euler
term. Substituting \((\Gamma Z)_a=\Gamma_a Z\) in the free
gravitino equation gives
\[
 E_a(\Gamma Z)=9(\Gamma_a D-p_a)Z .
\]
Integrating by parts puts the free equation on the left
leg. In particular, at weight three \(Z=\xi\). Even in this
case the field redefinition is polynomial in momentum and
requires no division by \(p^2\).

\subsection{Equations of motion and their gauge identities}
The undeformed local component master action is available in
\cite[Eqs.~(4.36), (5.1)]{Michishita2016}. Its variables include the
two stages of three-form reducibility. In a formal neighborhood of
the flat frame, the antisymmetric frame and its shifted Lorentz
ghost are an algebraic contractible pair. The linear shift is
invertible and its formal inverse exists order by order, so it
does not alter local cohomology. One may work in the symmetric
frame slice and use the metric variables above.

We still need to check that the BV construction accounts for all
relations among the field equations. This requires exactness of
the Koszul--Tate differential at positive antifield number. We
can establish it from the momentum-space calculation above.

We assign field degree one to each field, ghost and antifield
and to each of their derivatives at a point. A polynomial in
momentum represents a finite linear combination of these
derivatives. At field degree one the Koszul--Tate differential
therefore gives the same complex of free equations and gauge
identities as above, including the two reducibility maps for the
three-form given by exterior multiplication by the momentum.
The momentum-space argument proves exactness at positive
antifield number for these linear expressions.

As a vector space this complex splits into its homology at
antifield number zero and contractible pairs. A contractible
pair consists of two variables $u,v$ with
$\delta_{\rm free}u=v$ and $\delta_{\rm free}v=0$. For example,
we can pair a field antifield with the corresponding independent
free equation of motion.

Define $h$ on each pair by $hv=u$ and $hu=0$, and set it to zero
on the representatives of the homology. Extend both operators to
polynomials by the graded product rule. Then
\[
 \{\delta_{\rm free},h\}=N ,
\]
where $N$ counts the total number of factors belonging to the
pairs.

If $\delta_{\rm free}P=0$ and $NP=mP$ with $m>0$, then
\[
 P=\delta_{\rm free}\left(\frac{hP}{m}\right).
\]
Every monomial of positive antifield number contains at least
one member of a pair. Decomposing a polynomial according to $N$
therefore proves exactness at positive antifield number.
At antifield number zero the homology
consists of polynomials in the fields, ghosts and their derivatives
at a point, modulo the free equations of motion and their derivatives.

The nonlinear Koszul--Tate differential of the component master
action has this linear part and terms raising the total field
degree. If a positive-antifield cycle has lowest field degree
\(n\), take a free primitive at degree \(n\) and subtract its full
nonlinear differential. The remainder starts above \(n\). This
recursion proves exactness at positive antifield number order
by order in the fields. At fixed field degree and finite derivative
order we work in a finite-dimensional space. By complete reducibility
we can choose the primitive to transform in the same Lorentz
representation as the source. This use of the free complex
requires
translation-invariant polynomial differential operators and the
ordinary local gauge and reducibility complex. It gives no
classification of invariant primitives in a smaller nonlinear
tensorial algebra.

\section{From the component algebra to the closed eleven-form}
\label{app:superspace}

The descent of Section~\ref{sec:existence} uses identities on
the undeformed equations of motion. Here we explain why it
gives a local functional of the ordinary component fields.
The issue is that the component supersymmetry algebra closes
only on shell.

\subsection{The gauge algebra on shell}

We work with functions of the frame, gravitino, three-form
potential and their derivatives. We identify expressions that
differ by terms proportional to the equations of motion or their
derivatives, including the gravitino equation. Such terms form
a differential ideal. The gauge variation of the
equations belongs to this ideal. Indeed, Euler differentiation
of the Noether identity gives the negative formal adjoint of
the linearized gauge transformation acting on the equations.
Setting the antifields to zero and taking this quotient therefore
gives a differential $s$ on fields, ghosts and their derivatives
with $s^2=0$.
We keep the two stages of form reducibility.

We use the component algebra of \cite[Eqs.~(2.1)--(2.13),
(2.21)--(2.27), (3.16)--(3.19), (4.9) and (4.15)]{Michishita2016}.
With the left differential, the diffeomorphism, supersymmetry
and Lorentz ghosts are $u^m=-c^m$, $k^\alpha=-c^\alpha$,
$\ell^{ab}=c^{ab}$ in that reference. The sign of $k$ accounts
for the position of the odd transformation parameter.
Put $a=i/4$, $K^m=-a\bar k\Gamma^m k/2$, with $k$ commuting.
Using the hatted connection and four-form of that reference,
the transformations are
\begin{align*}
 su^m&=u^n\partial_n u^m+K^m,\\
 sk&=u^n\partial_n k+\tfrac14\ell_{ab}\Gamma^{ab}k-K^m\psi_m,\\
 s\ell^{ab}&=(\ell^2)^{ab}+u^m\partial_m\ell^{ab}
       +K^m\widehat\omega_m{}^{ab}\\
 &\quad-\frac{a}{288}\bar k
 \big(\Gamma^{abcdef}\widehat F_{cdef}
      +24\Gamma_{cd}\widehat F^{abcd}\big)k .
\end{align*}
Here the gamma products are antisymmetrized with unit weight.

The diffeomorphism ghost $u^m$ and the differential $dx^m$ both
anticommute. The supersymmetry ghost $k^\alpha$ commutes, just as
the differential $d\theta^\alpha$ of a Grassmann coordinate does.
This suggests combining the ghosts with the component fields to
construct the superspace vielbein and connection.

Place differential forms on the left and use the sum of form
degree and statistical parity for signs. Define
\[
 Q=d_x+s,\quad y^m=dx^m+u^m,\quad E^a=y^m e_m{}^a,\quad
 P=k+y^m\psi_m,\quad\Omega=y^m\widehat\omega_m-\ell .
\]
Writing $D=Q+\Omega$ in the appropriate representation, one finds
\begin{align*}
 DE^a&=-\tfrac i8\bar P\Gamma^aP,\\
 DP&=-y^m M_m P+y^my^n(\widehat D_m+M_m)\psi_n,\qquad
 M_m=\tfrac1{288}(\Gamma_m{}^{bcde}-8e_m{}^b\Gamma^{cde})
                         \widehat F_{bcde}.
\end{align*}
For example, $Qy^m=y^n\partial_n u^m+K^m$ cancels the coordinate
index variation in $Q(y^me_m{}^a)$. In $DP$ the term $-K^m\psi_m$
in $sk$ cancels the remaining translation. By supercovariance
the curvature $Q\Omega+\Omega^2$ contains no derivatives of the
ghosts. Its coefficient at $y=0$ is the last bilinear in
$s\ell^{ab}$ with the opposite sign. This gives the relative
coefficient of the two gamma structures used in the quartic
curvature test.

The generalized four-form is
\[
 {\cal G}=\tfrac1{24}y^my^ny^py^q\widehat F_{mnpq}
         +\tfrac i{16}\bar P\Gamma_{ab}P E^aE^b .
\]
At ghost number zero the bilinear cancels the gravitino term
in $\widehat F$, giving $d_x C$. By the two torsion equations
and supercovariance, $W=Q{\cal G}$ has no derivatives of ghosts.
If its first nonzero ghost degree were $r>0$, then $QW=0$
would give $d_x W_r=0$. Each independent first derivative of a
ghost $c$ requires $dx^m\wedge\partial_c W_r=0$ for every $m$.
Since the ordinary form degree is $5-r<11$, all these partial
derivatives vanish. This contradicts positive ghost degree.
Hence $Q{\cal G}=0$.

\subsection{Odd coordinates and local transformations}

We can obtain the $\theta$ expansion of a superfield by successive
supersymmetry transformations of its lowest component. For local
supersymmetry the commutator of two transformations also gives
gauge transformations with field-dependent parameters and terms
proportional to the equations of motion. The relation $s^2=0$
on the component equations incorporates these features of the
algebra. We will first solve for the variation along
$\theta\to t\theta$ and then use $s^2=0$ to recover the
variations in every odd direction.

Let $N=\theta^\alpha\partial_{\theta^\alpha}$ be the Euler vector
field in the odd coordinates and put $h=\iota_N$. By Cartan's
formula,
\[
 {\cal L}_N=d_\theta h+h d_\theta .
\]
Under the rescaling of $\theta$, each $d\theta$ scales by the
same factor. Thus $\mathcal L_N$ acts on a monomial with $r$ powers
of $\theta$ and $m$ powers of $d\theta$ by multiplication by
$n=r+m$. We can invert it at every positive degree by dividing
by $n$, just as in the proof of the Poincar\'e lemma by radial
integration.

We seek a multiplicative map $\rho$ from
the on-shell algebra of fields and ghosts to superforms, requiring
it to commute with total $x$ derivatives and to satisfy
$d_\theta\rho=\rho s$. On pulling back to $\theta=0$ we retain
the fields and set the ghosts to zero. For each generator $z$ we
prescribe $h\rho z=b_z$, where $b_k=\theta$ and all other $b_z$
vanish. Cartan's formula then gives the recursion
\[
 {\cal L}_N\rho z=d_\theta b_z+h\rho(sz).
\]
Each nonzero contraction on the right replaces a ghost by $\theta$,
so the coefficient at each positive degree is determined by lower
coefficients. Contracting the recursion gives back the prescribed
$b_z$. Since the $d\theta$ commute, we work at fixed ghost and
form degrees.

Since $s^2=0$ only on shell, we must first check that the
recursion preserves the equations of motion. Let $E$ be any
component equation or any of its spacetime derivatives. The
$b_z$ vanish for the fields, so the product rule gives
\[
 {\cal L}_N\rho E=h\rho(sE).
\]
By the Noether identity, each term in $sE$ contains an equation
of motion or one of its derivatives. The contraction $h$ acts
only on the ghost factor and supplies a power of $\theta$.
Thus at degree $n>0$ the right hand side involves images of
the equations only at degrees below $n$. They vanish at degree
zero on the initial solution, so $\rho E=0$ by induction.

We can now check the equation in every odd direction.
For the defect $Z=d_\theta\rho-\rho s$
the product rule gives $hZ=0$, while nilpotence gives
$d_\theta Z=-Zs$. It follows that $\mathcal L_N Z=0$ and the
initial value gives $Z=0$. This establishes the full differential
identities, including those with no radial contraction.

At $\theta=0$ the spinor block of the frame is the identity since $\rho k$ starts
with $d\theta$. The inverse frame gives
$\nabla_a|=e_a{}^m(\partial_m+\Omega_m)|-\psi_a{}^\alpha\nabla_\alpha|$.
The primitive
\[
 {\cal C}=C+\sum_{n>0}\frac1n h(\rho{\cal G})_{(n)}
\]
has $d{\cal C}=\rho{\cal G}$. These operations require finitely
many derivatives at each degree and an invertible frame.

We have constructed superfields from a solution of the component
equations. We must still show that a local supersymmetry
transformation of this solution gives an equivalent superspace
geometry. In particular we must account for derivatives of the
arbitrary supersymmetry parameter $\epsilon(x)$. To do this we
extend the construction to a family of component configurations
depending on an even parameter $t$.

Define the contraction $I$ by $I k=\epsilon$ and let it commute
with ordinary spacetime derivatives. Thus $I$ takes each derivative
of $k$ to the corresponding derivative of $\epsilon$.
Write $D_t=s+d_t$. Since $D_t^2=0$, the graded Jacobi identity gives
\[
 [D_t,[D_t,tI]]=\tfrac12[[D_t,D_t],tI]=0 .
\]
Thus $\exp([D_t,tI])$ commutes with $D_t$. Evaluation at zero ghosts
gives a path of initial data for the recursion, with the
infinitesimal component transformation at $t=0$. Since gauge transformations
preserve the equations of motion, the same induction and defect
calculation apply with $d_\theta+d_t$. For clarity,
let the initial images of the three primary ghosts for coordinate,
supersymmetry and potential transformations be $dt\,\nu_t$,
$dt\,\kappa_t$ and $dt\,B_t$. If the initial four-form is
$G_x+dt\,G_t$, then
\[
 G_t=\iota_{\nu_t}d_x C+\delta_{\kappa_t}C,\qquad
 \partial_t C-G_t=d_x(\iota_{\nu_t} C+B_t).
\]
Thus the starting potential on the path is
$C(t)+dt(\iota_{\nu_t} C+B_t)$. This supplies its primitive
before applying the odd homotopy.

On each slice choose $V$ so that its contractions with the two
frame forms equal their $dt$ coefficients. Then $\partial_t-V$
annihilates both frame forms and hence their torsion and curvature
expressions. Cartan's formula gives a superdiffeomorphism along
$V$ with a compensating Lorentz transformation and a potential
shift $d\iota_{\partial_t-V}{\cal C}$. The same construction
with a coordinate, Lorentz or form parameter gives the
corresponding ordinary gauge variation. On the closed form
$\mathcal C X_8-K_{11}$ the Lie derivative is exact, the Lorentz
variation cancels, and the potential shift contributes an exact
form since $dX_8=0$. Pulling back gives invariance up to the
component equations of motion and a total derivative for arbitrary
values of the gauge parameters and their derivatives at a point.

\subsection{Finite checks}
The scripts in the electronic supplement check the Clifford
algebra calculation and the saturation of the pure spinor ideal.
They also check the normalization of the external states and
the integrals of $X_8$ on compact eight-manifolds.

In the five-bit basis,
$\Gamma_{2j}$ flips bit $j$ with sign $(-1)^{\sum_{k<j}b_k}$,
$\Gamma_{2j+1}$ has the additional factor $i(-1)^{b_j}$,
and $\Gamma_{10}$ is total bit parity. Take $C$ to be the ordered
product of the odd-index matrices. The first bit is least significant.
The six-index product in the curvature is fully antisymmetric.
The computations use complexified Euclidean matrices, related by
a change of complex orthonormal basis to the Lorentzian algebra.

As a second check of the topological obstruction to removing
$C_3\wedge X_8$ by a local field redefinition, we can replace
$K3\times K3$ by a smooth sextic hypersurface $Y$ in
$\mathbb{CP}^5$. Let $H$ be the restriction of the hyperplane
class to $Y$. The normal bundle sequence gives
$c=(1+H)^6/(1+6H)$, so $c_1=0$, $c_2=15H^2$, $c_4=435H^4$
and $\int H^4=6$. Hence $\int X_8=-2610/24$ from
$p_1=-2c_2$, $p_2=c_2^2+2c_4$. Both tests use a Lorentzian
product with three flat directions, without analytic continuation
of the compact metric.

\section{Normalization in a fixed wave basis}
\label{app:normalization}

The four-graviton amplitude fixes our normalization $b_4$.
To compare it with the coefficient $\beta$ of $C_3\wedge X_8$
we must also fix relative phases of states in the supermultiplet.
We use momenta in a four-plane so that we can work with the
four-dimensional helicity states of Appendix~\ref{app:kinematics}.

\subsection{Two gravitons and two gravitini}
Order the Grassmann variables first by particle and then by
flavor. Expand the supersymmetry delta function
$\prod_{A=1}^8\sum_{i<j}\langle ij\rangle\eta_i^A\eta_j^A$.
Each interchange of two Grassmann variables gives a minus sign.
For $h^-h^-h^+h^+$ the variable $\eta_2^1$ must pass the seven
remaining variables on leg 1, $\eta_2^2$ must pass six, and so on.
This gives $7+6+\cdots+1=28$ interchanges, so the coefficient is
$+\langle12\rangle^8$. For $h^-\psi^-_{\widehat1}\psi^+_1h^+$
the first pair uses legs 1 and 3, the other seven use 1 and 2.
Here a hat omits that index. Moving $\eta_3^1$ past the other
seven pairs gives 14 interchanges, and ordering those pairs gives
another 21, for a total of 35. Dividing by the graviton coefficient gives
$-\langle13\rangle/\langle12\rangle$. With
\[
\lambda=((1,0),(0,1),(1,1),(1,-1)),\quad
\tilde\lambda=((-1,-1),(-1,1),(1,0),(0,1))
\]
the momentum sum vanishes and $\langle12\rangle=\langle13\rangle
=[34]=1$. Thus the component is $-b_4$ when the graviton
wave gives $b_4\langle12\rangle^4[34]^4$.

\subsection{Relative normalization of the three-form coupling}

We compare two components of the same five-particle
superamplitude. The first contains four gravitons and the scalar
which changes the volume of the internal seven-torus. We can fix
its normalization by varying the four-graviton coupling with
respect to this volume. For the second we take four internal
metric fluctuations and one internal component of the three-form,
\[
 h_{48},\qquad h_{58},\qquad h_{68},\qquad h_{78},\qquad C_{8\,9\,10}.
\]
These five states are all scalars in four dimensions. Their
amplitude measures the coefficient of $C_3\wedge X_8$ directly.
Supersymmetry relates the two measurements.

Take $+\beta C_3X_8$, hence $-\beta K_{11}$ for the tensorial term,
and suppress the common amplitude $i$, momentum delta function and
coupling powers. For canonically normalized external states an off-diagonal
internal metric perturbation has both entries one, a helicity
dyad is $\sqrt2\,e\otimes e$ and a basis three-form with indices in
increasing order has coefficient one. Use $dx^0\wedge\cdots\wedge dx^{10}$ and
$d\mapsto ip_\mu dx^\mu$. For the Pauli matrix take
$-p_0 {\bf1}+\sum_{j=1}^3p_j\sigma_j=\lambda\tilde\lambda^T$.
Omitting the minus sign reflects one component and preserves the
Gram matrix while negating the four-covector determinant.

With the flux and fermions set to zero, the seven-form $M_7$
of Section~\ref{sec:Euler-obstruction} vanishes identically.
In a monomial with $r$ curvatures and $k$ covariant derivatives,
$2r+k=7$. One epsilon would leave $4r+k+11-7$ contracted slots,
an odd number. With metric contractions each curvature contributes
at most two alternating free slots by algebraic Bianchi. Saturation
requires every derivative to be free and every curvature to supply
two slots. Use $R_{[a|i|b]j}=R_{abij}/2$ to put those slots in
one pair. The innermost derivative on a differentiated curvature
then vanishes under antisymmetrization by differential Bianchi.
There is at least one derivative. Thus the only vertex linear in the three-form potential is
$C_3\wedge X_8$, up to a total derivative. With one
external form, the forest argument permits a chain from that vertex,
but its minimum valence is already five.

\minorheading{The soft scalar limit}
For momenta in a four-plane we use the Ward coordinates
$\xi^A=\eta_5^A+([45]\eta_3^A+[53]\eta_4^A)/[34]$.
The derivative supercharges annihilate each $\xi^A$ by the
Schouten identity for the square spinors. The general solution
of the Ward identities is the supersymmetry delta function
times a polynomial in these eight coordinates. The transverse $\mathrm{Spin}(7)$ singlets have degrees
$0,4,8$ by the exterior generator calculation in the supplement.
Each scalar has Grassmann degree four. Both components we want
therefore have degree 20, since two negative-helicity gravitons
supply degree 16 and two positive-helicity gravitons supply zero.
After extracting the 16 supersymmetry factors, only the unique
degree-four singlet in the $\xi^A$ can contribute.

For the unit trace wave the component with four gravitons is
$\sqrt7 b_4\langle12\rangle^4[34]^4$.
To see why the soft limit suffices, recall that a cubic of exterior degree 8 or 16 sewn to the quartic of
degree 16 loses eight internal variables. Neither result has
degree 20. Without residues the trace component is polynomial
and hence fixed by its soft value. In the constant-modulus family
$ds_{11}^2=e^{-\rho}ds_4^2+e^{2\rho/7}ds_7^2$
the Einstein kinetic term is $-9(\partial\rho)^2/14$ and the
curvature density scales as $e^{-\rho}e^{4\rho}$. Differentiating
in $\varphi=3\rho/\sqrt7$ gives the stated factor. Use the displayed Einstein-frame change of fields also in the
leading action. The volume contributes $e^{-\rho}$ and the
four-dimensional curvature contributes $e^\rho$, so there is no
$\varphi hh$ cubic even off shell. In the $h\varphi\varphi$
attachment $h$ is the hard four-dimensional transverse graviton
at momentum $p$, and $k$ is the soft scalar momentum.
Then $h^{ab}k_a(p+k)_b=h^{ab}k_ak_b=O(k^2)$ in soft scaling.
Division by the simple propagator leaves a soft zero. For a weight-eight soft cubic, of eight momenta built
from $p,k$, at most two hard momenta can end on the internal
metric wave. Hard transversality eliminates the external slots.
Nullity then forces at least three soft factors. A quadratic
insertion on the shifted line carries at least two powers of
$(p+k)^2$ by the quadratic list. It cancels both propagators.
All remaining hard channels are regular for generic hard data.
Inserting a constant scalar in their sum differentiates the
four-point tree, including internal propagators by
$\partial D^{-1}=-D^{-1}(\partial D)D^{-1}$. External graviton
norms are constant in this frame.

\minorheading{The relative phase of the three-form}
The identification of a three-form polarization with a state in
the Grassmann representation involves a phase. This phase matters
because the interaction we wish to normalize contains an odd
number of three-form potentials. We can fix it entirely within
two-derivative supergravity.

We use the signed octonionic matrices $\gamma_a$ specified in
\texttt{check\_five\_point.py} and let $\omega(A)$ denote the
two-form with upper-triangular entries of a skew matrix $A$.
In this frame $h_{a8}$ uses the unit normalization of
$\omega(\gamma_a)\wedge\omega(\gamma_8)$ for internal $a=4,\ldots,7$,
with internal indices shifted down by four in code.
$C_{8910}$ uses the signed sum over permutations of $8,9,10$ of
$\omega(\gamma_a)\wedge\omega(\gamma_b\gamma_c)/\sqrt{288}$,
multiplied by $+i$. The ordinary cubic gives $i\sqrt2$
against the unphased exterior coefficient $-\sqrt2$.
Thus a common phase $z$ of the three-form wave obeys $z^3=-i$.
The kinetic pairing, equivalently the $h^-CC$ cubic with the
graviton convention held fixed, gives $z^2=-1$. Together the two
conditions select $z=+i$.
The positive trace is minus the integral Cayley vector returned
by the nullspace calculation divided by $\sqrt{14}$, from the
trace--vector--vector cubic $-6\sqrt{14}/7$. The supplement
evaluates both cubics.

\minorheading{Matching the five-particle amplitudes}
For the four metric waves and the three-form wave specified
above, put $D=\det(p_1,\ldots,p_4)$ in covectors and
$S=\sum (p_i\cdot p_j)(p_k\cdot p_l)$ over the three pairings.
The four exterior curvatures must take one distinct internal
index each, leaving a common index 8. Each gives a bivector
$(p_i\wedge e^8)/2$ in the trace and $p_i\wedge e^{3+i}$
outside it. Thus the ordered traces sum to $DS$ and $2DS$
respectively, leaving $DS/2$ for $C_3Q_8$,
$Q_8=192(2\pi)^4X_8$. The two sets of momenta satisfying momentum conservation in
\texttt{normalization.py} give
\[
(C_3Q_8,\mathcal A_5/b_4)=
(-15335424,61341696),\quad(-729000000,2916000000).
\]
In both cases $\mathcal A_5/b_4$ is $-4$ times the matrix
element of $C_3Q_8$. Since $X_8=Q_8/[192(2\pi)^4]$, matching
the two calculations gives $b_4/\beta=-1/[768(2\pi)^4]$.
Four unit graviton waves give $b_4=96c$ for $c\,t_8t_8R^4$
by the trace contraction in \texttt{check\_mixed\_component.py}.
For orientation $\mathrm{vol}_{11}=\mathrm{vol}_{10}\wedge dy$
and $C_3=A_3+B_2\wedge dy$, the odd terms reduce, per circle
length, to $\beta B_2X_8$ and
$-(B_2dA_3dA_3+2A_3dA_3dB_2)/6$.
Integrating by parts gives $-B_2dA_3dA_3/2$.
The ten-dimensional reduction agrees with the ratio
$96[(2\pi)^2/(9\cdot2^{13})]/[-(2\pi)^6]$ obtained by Liu and
Minasian~\cite[Eqs.~(2.42)--(2.44)]{LiuMinasian2013BField}. We use the signs of
those ten-dimensional equations here. The eleven-dimensional
formula (6.17) in that reference differs in sign. Changing the
sign of $C_3$ alone also reverses the ordinary Chern--Simons term.
This is a relative physical calibration, independent
of a direct evaluation of the tensorial top component.

\subsection{Four gravitons and several scalars}
\label{app:scalar}

We explain the choice of the five columns in \eqref{eq:simultaneous}.
Let $M$ be the internal metric, $V=\sqrt{\det M}$ and set $V=1$
at the origin. At constant moduli the factor multiplying the
four-dimensional curvature interaction is $f=V^3$, as we saw
above.

The massless scalars of 11-d SUGRA compactified on $T^7$
parametrize the coset $E_{7(7)}/SU(8)$. For a single soft scalar
we only needed the first derivative of $f$. Higher ordinary
derivatives depend on the choice of scalar coordinates. For
example, along a geodesic $\phi(t)$ with initial tangent $x$,
\[
 \left.\frac{d^2}{dt^2} f(\phi(t))\right|_{t=0}
 =x^i x^j\big(\partial_i\partial_j f
              -\Gamma^k{}_{ij}\partial_k f\big)_{\phi(0)} .
\]
The connection term comes from the geodesic equation. In Riemann
normal coordinates about the vacuum the geodesic is a straight
line. A straight line in the components of the internal metric
and three-form need not have this property.

A convenient experiment uses $m$ copies of the same complex
scalar $x$, a decomposable four-form in the eight flavor indices.
Why are there no poles in this amplitude? Choose a flavor
basis in which $x$ is proportional to $e^{0123}$, transforming
the coupling tensors as well. This is a choice of basis and
requires no $SU(8)$ symmetry of the correction. The first four
flavors occur $m$ more times than the last four. In a residue
the ordinary supergravity amplitude has equal numbers of every
flavor by $SU(8)$ invariance, and the internal integration
removes one of each. On the corrected side with $r$ legs each
flavor occurs at least twice and at most $r-2$ times by the
Ward identities. The largest possible difference is therefore
$r-4<m$. All residues vanish. The graviton helicities then
fix the polynomial to be a constant times
$\langle12\rangle^4[34]^4$.

To find the constant we can take the scalar momenta to zero
one at a time. Inserting a zero-momentum scalar at a vertex
differentiates its coupling. Inserting it on an internal
line differentiates the propagator, as follows from
$\partial K^{-1}=-K^{-1}(\partial K)K^{-1}$ for a kinetic
operator $K$. We must also check attachments to external legs,
where a propagator can go on shell. There is no corrected cubic
vertex. In normal coordinates there is no ordinary cubic scalar
interaction, and the neutral scalars have no coupling to a
single vector. Graviton exchange between two copies of $x$
vanishes since their invariant pairing is proportional to
$x\wedge x=0$. For a soft scalar of momentum $q$ attached to
a hard graviton of momentum $p$ and polarization $H$, the
numerator $q_aH^{ab}(p+q)_b=q_aH^{ab}q_b$ vanishes faster
than the denominator $2p\cdot q$.

Transporting $x$ parallel to itself along the geodesic, we
can repeat the argument at each point. The coefficient in
units of $b_4$ is the $m$th derivative of $f$ along this
geodesic, with no $1/m!$ for labelled particles. This is the
consecutive soft limit of the scalar amplitude
\cite[Sec.~2]{WangYin2015}.

Why does this restricted experiment suffice? The powers
$x^{\otimes m}$ span the irreducible representation of
$SL(8)$ with Young diagram $(m,m,m,m)$. Indeed, the orbit
contains a highest weight vector and spans an invariant
subspace. We only need the restriction of the local scalar
tensor to this representation. The numbers of $\mathrm{Spin}(7)$
singlets for $m=1,2,3,4$ are $1,2,2,3$, respectively. For example, take the
eight weights $(\pm1,\pm1,\pm1)$ of the spinor in doubled
weight coordinates and denote their elementary characters
by $e_k$. The character is $\det(e_{4-i+j})_{1\leq i,j\leq m}$.
Multiplying by $\prod_{\gamma>0}(1-e^{-\gamma})$ for the
positive roots of $\mathrm{Spin}(7)$ and taking the constant
term gives these multiplicities.

Write $\Omega(x)$ for contraction with the integral Cayley
form, normalized to have squared length 14, and put
$N(x)=\sum_{i<j<k<l}x_{ijkl}^2$, with no complex conjugation.
Here $N$ is the bilinear norm in the chosen frame, distinct
from the wedge pairing. On the decomposable family
$x=a e^{0123}+b e^{0124}$ choose the orientation so that
$\Omega(x)=a$. Then $N(x)=a^2+b^2$. The two cubics
$\Omega^3,\Omega N$ and the three quartics
$\Omega^4,\Omega^2 N,N^2$ are separately independent even on
this family. This allows us to determine all five coefficients
by a two-parameter calculation.

How can we follow the volume along a geodesic which also excites
the three-form? The masses of Kaluza--Klein momentum states
measure the inverse internal metric, with an additional factor
of $V^{-1}$ in the mass squared from the rescaling to the
four-dimensional Einstein frame. The seven momentum columns of
the 56-bein encode this quadratic form~\cite[Eq.~(4.4)]{GodazgarEtAl2014}.
Their Gram matrix, normalized to the identity at the origin, is
$K=V^{-1}M^{-1}$. Since $M$ is a seven-dimensional metric,
\[
 \det K=V^{-7}(\det M)^{-1}=V^{-9},\qquad
 f=V^3=(\det K)^{-1/3}.
\]
Here are some details of the calculation
in the exterior basis. Let $\Gamma$ be the $28\times7$ matrix
whose columns are the upper triangles of the seven octonionic
Clifford matrices, so that $\Gamma^t\Gamma=4\,{\bf 1}$.
Put $A(x)_{ij,kl}=x_{ijkl}$ on ascending pairs. In the
orientation with negative top exterior state the tangent and
momentum columns are represented by
\[
 P_x=\begin{pmatrix}0&A(x)\\-A(*x)&0\end{pmatrix},
 \qquad W=\begin{pmatrix}\Gamma\\\Gamma\end{pmatrix},\qquad
 K(t)=\tfrac18 W^t\exp(-\sqrt2\,tP_x)W .
\]
The star here acts in the eight flavor directions.
The coefficient in the exponential is fixed by the breathing
mode. For the unit Cayley direction $x=\Omega/\sqrt{14}$,
$*\Omega=-\Omega$ and $A(\Omega)\Gamma=3\Gamma$, giving
$f'(0)=\sqrt7$ as required.

For decomposable $x$, $A(x)A(*x)=A(*x)A(x)=0$, as one sees
by choosing a frame adapted to the four-plane and then
continuing polynomially. The exponential terminates at first
order. For our two-parameter family, $K(t)$ consists, up to
changes of orthonormal basis, of one unit entry and three
copies of the matrix
\[
 \begin{pmatrix}
 1-at/\sqrt2 & bt/(2\sqrt2)\\
 bt/(2\sqrt2)&1
 \end{pmatrix}.
\]
Taking the determinant and differentiating gives
\begin{align*}
 f(t)&=\big(1-at/\sqrt2-b^2t^2/8\big)^{-1},\\
 f'(0)&=\frac{\Omega}{\sqrt2},\qquad
 f''(0)=\frac{3\Omega^2+N}{4},\\
 f'''(0)&=\frac{3\sqrt2}{4}(\Omega^3+\Omega N),\\
 f''''(0)&=\frac{15\Omega^4+30\Omega^2N+3N^2}{8}.
\end{align*}
Only the first two derivatives enter as lower-point data.
We leave the cubic and quartic coefficients free in
\eqref{eq:simultaneous} so that we can compare the result
with the last two lines above.
We use the full third derivative as one cubic and allow an
independent multiple of $\Omega^3$. We normalize this extra
cubic by $2\sqrt2$ so that both cubic columns have rational
entries in our wave basis. In the order used for the determinant
in Section~\ref{sec:system}, the five polynomials defining $T$
in \eqref{eq:simultaneous} are
\[
 \left(
 2\sqrt2\,\Omega^3,\quad \frac{3\sqrt2}{4}(\Omega^3+\Omega N),\quad
 \frac{15}{8}\Omega^4,\quad \frac{30}{8}\Omega^2N,\quad
 \frac{3}{8}N^2
 \right).
\]
To obtain the scalar tensor for each column we polarize the
polynomial, then project onto the representation spanned by
$x^{\otimes m}$ for decomposable $x$. We use the orthogonal
projection in the basis in which the elementary four-forms
$e^{ijkl}$ with $i<j<k<l$ are orthonormal. For example, the trilinear form for $\Omega N$ is
\[
 \tfrac13\big(\Omega(x)\,y\cdot z+\Omega(y)\,z\cdot x
                    +\Omega(z)\,x\cdot y\big),
\]
where $x\cdot x=N(x)$. The projection leaves its value on
three identical decomposable scalars unchanged.

The second column already contains the full cubic, including
its $\Omega^3$ term. The zero in $\alpha=(0,1,1,1,1)^t$ thus
means that no \emph{additional} pure $\Omega^3$ term is needed.
The file \texttt{scalars.py} in the electronic supplement gives
the matrices and the character calculation.

\section{Counting the leading bosonic vertices}
\label{app:counting}
We first count curvature polynomials before imposing momentum
conservation. For the higher multiplicities in
Section~\ref{sec:action} we then explain how to remove total
derivatives.

\subsection{Four-graviton measurements}
\label{app:curvature}

In the calculation of Section~\ref{sec:curvature},
the Weyl tensor has the following character in terms of the
vector representation $V$,
\[
 W=\mathrm{Sym}^2(\Lambda^2 V)-\Lambda^4 V-\mathrm{Sym}^2 V.
\]
The two subtractions impose the algebraic Bianchi identity and
remove the Ricci tensor. The singlet multiplicity in
$\mathrm{Sym}^4 W$ is seven. One can get the bound directly
by drawing a vertex for each Weyl tensor and an edge for each
contracted pair of indices. There are no self-contractions.
Label the four Weyl tensors by $1,\ldots,4$. Suppose the first
tensor shares $a,b,c$ indices with the second, third and fourth
tensors, respectively. Then $a+b+c=4$. Since each tensor has four
indices, the pairs $(3,4)$, $(2,4)$ and $(2,3)$ must also share
$a,b,c$ indices, respectively. For example, $(4,0,0)$ gives
$(W_{abcd}W^{abcd})^2$. Up to permutations the possibilities are
$(4,0,0)$, $(3,1,0)$, $(2,2,0)$ and $(2,1,1)$.
At a vertex the
three signed pairings sum to zero by the Bianchi identity.
Imposing this relation and identifying equivalent pairings under
edge and vertex permutations with their signs leaves respectively
$1,1,2,3$ contractions. A single alternating tensor cannot occur
since it would leave five unpaired indices.

For a transverse traceless wave $h_i=e_i\otimes e_i$ with
$e_i^2=p_i^2=p_i\cdot e_i=0$, write $F_i=p_i\wedge e_i$.
Then $R_i=F_i\otimes F_i/2$ and the multilinear coefficient of
$t_8t_8 R^4/96$ is
\[
 \frac{4!}{96\cdot 2^4}\,t_8(F_1,F_2,F_3,F_4)^2
 =\frac{1}{64}\,t_8(F_1,F_2,F_3,F_4)^2 .
\]
We use $t_8(M,M,M,M)=24\,\operatorname{tr}M^4-
6(\operatorname{tr}M^2)^2$. For comparison, the ordinary
four-point supergravity amplitude multiplied by $stu$ is a
local weight-eight solution of the same Ward identities.
Uniqueness of the four-point superamplitude and the normalization in
Appendix~\ref{app:normalization} give $2stu\,\mathcal M_4^{(2)}$
in units of $b_4$, with the common gravitational coupling stripped.

The program \href{https://github.com/savsethi/M-theory-eight-derivative-action/blob/main/verification/analytic/curvature.py}{\texttt{curvature.py}}
in the electronic supplement evaluates the seven
contractions on six sets of waves. The momenta are
$(d,\pm d,0)$ and $(-d,\pm b,\pm c)$ in the first three
directions, with correlated signs, $d=m^2+1$, $b=m^2-1$,
$c=2m$ and $m=3,\ldots,8$. The transverse vectors in the file
use three additional negative axes, equivalent to multiplying
those components by $i$ in the Lorentzian frame.
The first six columns give determinant $808606$ modulo $1000033$.
The same calculation evaluates the Einstein amplitude by solving
the quadratic Ricci equation for each pair of the first three
waves and contracting the cubic Ricci tensor with $-h_4$.
On all six sets $2stu\,\mathcal M_4^{(2)}$ equals the displayed
$t_8$ contraction over the rationals. Since $L_4$ vanishes on
conserved waves and is nonzero on the product in
Section~\ref{sec:curvature}, these tests exhaust the seven
directions.

\subsection{Removing total derivatives}

Integration by parts identifies operators whose difference
contains an overall factor of the total momentum. In counting
operators we must also account for relations between these
total derivatives. For example, taking two divergences of an
antisymmetric tensor gives zero. The alternating sum below
implements these subtractions. We first check that it counts
all the relations.

In Appendix~\ref{app:locality} we allowed general local expressions
in the fields and imposed the gauge identities separately. Here
we start with expressions which are already invariant under the
linearized gauge transformations. For example, the three-form
potential enters only through its field strength and derivatives
of the field strength. This changes the space on which we impose
momentum conservation.

We complexify and use separate momentum variables for each leg.
Let $N$ be the external tensor product of the modules of linear
gauge invariant observables modulo equations of motion. For one
leg these are the kernels of the transposed gauge maps modulo
the images of the free kinetic operators. At a nonzero null momentum these
modules are free over the cone, by Appendix~\ref{app:locality}. At the vertex of the
cone their projective dimensions over the ambient polynomial
ring are bounded by 9 for a graviton and 7 for a form. To see the
bounds, before dividing by Euler images the form kernel is the
fourth syzygy of the residue field in the Koszul resolution.
Here the $k$th syzygy is the image of the $k$th differential
in a free resolution.
The metric kernel is the second syzygy of the cokernel of
$h_{ab}\mapsto p^a h_{ab}$. The Euler images have resolutions of
lengths three and one respectively, from the gauge complexes.
Taking cokernels gives the asserted bounds.

Write $h,f$ for the numbers of gravitons and forms. For $n=h+f\geq4$
and $2h+4f>11$ the eleven components of total momentum are a
regular sequence on $N$. This means that after setting the first
$k$ components to zero, multiplication by the next component
still has zero kernel for $0\leq k<11$. We check both this property and
the absence of extra classes supported only at vanishing external
momenta after imposing momentum conservation.
At a prime above the momentum ideal on the support, let $a$ legs be
zero and $b$ be nonzero. For $b\geq3$ the height is at least
$11a+b+11$. Indeed after eliminating a momentum the last null
condition is a nonzero equation on a product of irreducible cones.
For $b=2$ the bound is $11a+b+10$, since the two cones then give
the same condition. A single nonzero leg is impossible.
Subtract from these heights at most $b$ for the hard legs and
$9h_s+7f_s$ for the soft legs, with $h_s+f_s=a$, using the
localized tensor product resolution. This gives depth at least
eleven, strictly greater if $a>0$. At the origin all $h+f$ momenta vanish. The lower bound
on the depth there is
\[
 11(h+f)-(9h+7f)=2h+4f .
\]
Imposing the eleven components of momentum conservation as a
regular sequence lowers the depth by eleven. To guarantee positive
depth at the origin it suffices to have $2h+4f>11$. This bound
suffices for all the entries in the table of Section~\ref{sec:action}.
For four curvatures alone it gives only eight, so we treated that
case separately above.

The grade criterion for Koszul exactness now gives the claim. After quotienting, positive depth at every soft prime
excludes such an associated prime. Thus restricting to nonzero external momenta
loses no class supported at vanishing momentum.

\subsection{A finite character calculation}

Label an orthogonal group representation by the row lengths of
its Young diagram. With $j$ extra derivatives the independent
traceless components of the linearized Riemann tensor and the
four-form field strength transform, respectively, as
$[2+j,2]$ and $[1+j,1,1,1]$. Indeed antisymmetrizing a derivative
with the curvature or form indices gives the Bianchi identity,
and traces give the free field equations or their derivatives.
Put
\[
 H(t)=\sum_{j\geq0}t^{2+j}[2+j,2],\qquad
 F(t)=\sum_{j\geq0}t^{1+j}[1+j,1,1,1].
\]
The variable $t$ counts derivatives. The last factor in the
following expression removes total derivatives and restores
their relations with alternating signs. With $V$ the vector
representation, the desired count is the multiplicity of the
singlet in
\[
 [t^8]\ \mathrm{Sym}^h H(t)\,\mathrm{Sym}^f F(t)
 \sum_{\ell=0}^{11}(-t)^\ell\Lambda^\ell V .
\]
The symmetric powers act on the whole graded space. For example,
for two curvatures and four forms only the zeroth exterior power
can occur. For one curvature and five forms one must remove the
vector multiplicity at zero extra derivatives.

\Needspace{11\baselineskip}
Consider the $G^6\nabla^2$ entry in the table of
Section~\ref{sec:action}. The six field strengths account for
six derivatives, leaving two to distribute. We find 645 scalars
with two extra derivatives and 324 vector currents with one.
We must subtract the divergences of the currents, but these
divergences are not all independent. For any antisymmetric
tensor $K^{ab}$ the current $J^a=\partial_b K^{ab}$ satisfies
$\partial_a J^a=0$ identically. There are 27 such antisymmetric
tensors with no extra derivatives. They give the relations
among the divergences, so the count is
\[
                  645-324+27=348 .
\]
There are no further terms in the alternating sum since only
two derivatives were available.

When $2h+f=8$ there are no derivatives left to distribute.
A current built from the same linearized curvatures and field
strengths would have to have weight seven. In this case one
can count the strict polynomials directly, without using the
resolution of the momentum ideal. Writing $W$ for the Weyl
character above, we find
\[
 \begin{array}{c|rrrrr}
 (h,f)&(4,0)&(3,2)&(2,4)&(1,6)&(0,8)\\ \hline
 \dim\left(\mathrm{Sym}^h W\otimes
 \mathrm{Sym}^f(\Lambda^4 V)\right)^{SO(11)}
 &7&30&120&172&147 .
 \end{array}
\]
The first entry illustrates the distinction between this count
and the number of measurements. The quartic Lovelock density
is among the seven polynomials. Its four-graviton vertex
vanishes on conserved waves. Its first nonzero scattering
contribution must be included at the next order.

To extract the singlet multiplicity we integrate the character
over $SO(11)$. By the Weyl integration formula this amounts to
taking the constant term of the character times the normalized
Weyl measure on the maximal torus. The largest absolute exponent
of any one torus variable is at most eight in the character and
nine in the measure. Averaging over the nineteenth roots of unity
in each variable therefore gives the constant term exactly.
Indeed the average of $z^k$ vanishes unless $19$ divides $k$,
and the only such exponent between $-17$ and $17$ is zero.

The scripts
\href{https://github.com/savsethi/M-theory-eight-derivative-action/blob/3f62332850783f320bfd5dea06cacd1448708711/verification/local/goal-312/root/characters.py}{\texttt{characters.py}}
and
\href{https://github.com/savsethi/M-theory-eight-derivative-action/blob/3f62332850783f320bfd5dea06cacd1448708711/verification/analytic/minweight.py}{\texttt{minweight.py}}
in the electronic supplement perform the calculation with roots
of unity of orders 19, 23 and 29 in three different prime fields.
For the five entries displayed
above, the product of the three primes used in the calculation
exceeds even the dimensions of the full tensor spaces before
taking singlets.

At four points the same calculation gives 19 interactions
with two curvatures and two field strengths, 5 with one
curvature and three field strengths, and 15 with four field
strengths. Evaluating on conserved waves gives the same
three ranks. The remaining case
is $R^3\nabla G$, where the derivative can act on any factor.
The odd number of indices requires an epsilon tensor. By the
algebraic Bianchi identity at most two indices of each curvature
can enter it. We need all six of these indices, all four indices
of $G$ and the derivative. Antisymmetrizing the derivative with
the indices of the differentiated factor then gives zero by
the differential Bianchi identity.

\subsection{Matching successive interactions}
\label{app:lift}

Why is the count of linearized interactions sufficient for
the nonlinear problem? We need two properties of the particular
eleven-form of Section~\ref{sec:existence}.

First consider the part $K_{11}$ built from supergravity
tensors. Each curvature in $X_8$ vanishes in flat superspace.
Even the first step $X_{0,8}=\tau H_{1,6}$ preserves the four
factors. Indeed, the equation holds coefficient by coefficient
in the quartic polynomial in the flux. The constant right
inverse of $\tau$ acts only on the form indices. Thus $H_{1,6}$
is quartic in the flux, even though the factor $G_{2,2}$ in
$K_{3,8}$ is constant. A superfield which vanishes identically
in flat superspace has the same property after a covariant
derivative, including a spinor derivative. By the product rule
and the same constant inverses, every subsequent step retains
at least four factors which vanish in flat superspace.

We take the spinor derivatives before setting the gravitino to
zero. The resulting bosonic tensor is defined on solutions of
the two-derivative equations. How do we write a representative
in terms of unconstrained fields? At the point of interest use
normal coordinates $y$, parallel transport the frame along
radii and choose radial gauge for $C$. For example, the potential
and the spin connection in this gauge satisfy
\[
 C_{abc}(y)=\int_0^1 t^3 y^d G_{dabc}(ty)\,dt,\qquad
 \omega_a(y)=\int_0^1 t y^b \mathcal R_{ba}(ty)\,dt ,
\]
where $\mathcal R$ is the curvature of $\omega$. Taylor expansion
expresses each derivative at the origin in terms of field
strengths and their derivatives. The torsion equation does the
same for the frame. At each order we can replace ordinary by
covariant derivatives using the lower orders. Every factor
with zero flat value thus contains at least one $R$ or $G$,
possibly differentiated. Contracting the frame indices gives
a covariant expression valid in any coordinates. The equality
holds modulo the full leading equations and their derivatives.
The gauge choices used in this construction preserve these
equations, as in Appendix~\ref{app:superspace}. The only explicit potential
in the action is in $C\wedge X_8$.

Second, we can keep this form of the answer as we remove
interactions already measured. Set aside the full $C\wedge X_8$
and $L_4$ interactions with their known coefficients. Suppose
the remaining difference starts with $n$ factors. Subtract the
covariant interactions determined by the $n$-particle measurements.
By the ranks above and in Section~\ref{sec:action}, the term
with $n$ fields is now zero in the linearized count. This means
it is a sum of tensor identities, Bianchi identities, exchanges
of commuting derivatives, free equations and their derivatives,
and divergences of currents built from the same linearized
tensors.

Covariantize each of these relations. A divergence still
integrates to a surface term. Moving derivatives into position
to use a Bianchi identity can give commutators. Each commutator
adds a curvature, acting also on any derivative indices.
After integrating by parts we can use the full equations
of \eqref{eq:two-derivative-action} to make the replacements
\[
 R_{ab}\ \longrightarrow\
 \frac1{12}G_{acde}G_b{}^{cde}
 -\frac1{144}g_{ab}G_{cdef}G^{cdef},\qquad
 d{*G}\ \longrightarrow\ -\frac12 G\wedge G .
\]
Each replacement adds a factor without changing the derivative
count. The discarded equations multiplied by local tensors
are precisely the first variation of $S_{\rm bos}^{(2)}$
under a local change of fields. Thus the remaining difference
starts with at least $n+1$ factors. Iterating through $n=8$
exhausts the possible terms at this weight. The argument
establishes the existence of the field redefinition without
requiring its explicit form.

\clearpage
\renewcommand{\bibsection}{\section*{\refname}\addcontentsline{toc}{section}{\refname}}
\providecommand{\href}[2]{#2}\begingroup\raggedright\endgroup


\begin{thebibliography}{10}

\bibitem{GreenGutperleVanhove1997OneLoop}
M.~B. Green, M.~Gutperle, and P.~Vanhove, ``One loop in eleven dimensions,''
  {\em Phys. Lett. B} {\bf 409} (1997) 177--184,
  \href{https://arxiv.org/abs/hep-th/9706175}{{\tt hep-th/9706175}}.

\bibitem{DeserSeminara1998}
S.~Deser and D.~Seminara, ``{Counterterms/M-theory Corrections to D=11
  Supergravity},'' 1998.
\newblock \href{https://arxiv.org/abs/hep-th/9812136}{arXiv:hep-th/9812136}.

\bibitem{DeserSeminara2005}
S.~Deser and D.~Seminara, ``{Graviton-Form Invariants in D=11 Supergravity},''
  2005.
\newblock \href{https://arxiv.org/abs/hep-th/0506073}{arXiv:hep-th/0506073}.

\bibitem{WangYin2015}
Y.~Wang and X.~Yin, ``Supervertices and Non-renormalization Conditions in
  Maximal Supergravity Theories,'' 2015.
\newblock \href{https://arxiv.org/abs/1505.05861v2}{arXiv:1505.05861v2}.

\bibitem{DuffLiuMinasian1995}
M.~J. Duff, J.~T. Liu, and R.~Minasian, ``Eleven Dimensional Origin of
  String/String Duality: A One Loop Test,'' {\em Nucl. Phys. B} {\bf 452}
  (1995) 261--282, \href{https://arxiv.org/abs/hep-th/9506126}{{\tt
  hep-th/9506126}}.

\bibitem{HoweTsimpis2003}
P.~S. Howe and D.~Tsimpis, ``On higher-order corrections in {M} theory,'' {\em
  JHEP} {\bf 09} (2003) 038, \href{https://arxiv.org/abs/hep-th/0305129v2}{{\tt
  hep-th/0305129v2}}.

\bibitem{SoueresTsimpis2017}
B.~Sou{\`e}res and D.~Tsimpis, ``Action Principle and the Supersymmetrization
  of {Chern--Simons} Terms in Eleven-Dimensional Supergravity,'' {\em Phys.
  Rev. D} {\bf 95} (2017) 026013, \href{https://arxiv.org/abs/1612.02021}{{\tt
  1612.02021}}.

\bibitem{VafaWitten1995}
C.~Vafa and E.~Witten, ``A One-Loop Test of String Duality,'' {\em Nucl. Phys.
  B} {\bf 447} (1995) 261--270,
  \href{https://arxiv.org/abs/hep-th/9505053}{{\tt hep-th/9505053}}.

\bibitem{SethiVafaWitten1996}
S.~Sethi, C.~Vafa, and E.~Witten, ``Constraints on Low-Dimensional String
  Compactifications,'' {\em Nucl. Phys. B} {\bf 480} (1996) 213--224,
  \href{https://arxiv.org/abs/hep-th/9606122}{{\tt hep-th/9606122}}.

\bibitem{CremmerJuliaScherk1978}
E.~Cremmer, B.~Julia, and J.~Scherk, ``Supergravity Theory in 11 Dimensions,''
  {\em Phys. Lett. B} {\bf 76} (1978) 409--412.

\bibitem{Tsimpis2004}
D.~Tsimpis, ``{11D supergravity at $\mathcal{O}(l^3)$},'' 2004.
\newblock \href{https://arxiv.org/abs/hep-th/0407271}{arXiv:hep-th/0407271}.

\bibitem{WittenFlux1996}
E.~Witten, ``{On Flux Quantization in M-Theory and the Effective Action},''
  1996.
\newblock \href{https://arxiv.org/abs/hep-th/9609122}{arXiv:hep-th/9609122}.

\bibitem{ElvangFreedmanKiermaier2010Ward}
H.~Elvang, D.~Z. Freedman, and M.~Kiermaier, ``Solution to the {Ward}
  Identities for Superamplitudes,'' {\em JHEP} {\bf 10} (2010) 103,
  \href{https://arxiv.org/abs/0911.3169}{{\tt 0911.3169}}.

\bibitem{Shaibat}
B.~Shaibat, ``Eleven-dimensional supervertices below sixteen derivatives,''
  2026.
\newblock \href{https://hexagonmath.org/pdf/2612.03281v1}{Preprint, revision
  1.0, 17 December 2026}.

\bibitem{BernDaviesDiVecchiaNohle2014}
Z.~Bern, S.~Davies, P.~Di~Vecchia, and J.~Nohle, ``Low-Energy Behavior of
  Gluons and Gravitons from Gauge Invariance,'' {\em Phys. Rev. D} {\bf 90}
  (2014) 084035, \href{https://arxiv.org/abs/1406.6987}{{\tt 1406.6987}}.

\bibitem{BarnichBrandtHenneaux1995I}
G.~Barnich, F.~Brandt, and M.~Henneaux, ``Local {BRST} cohomology in the
  antifield formalism. {I}. {General} theorems,'' {\em Commun. Math. Phys.}
  {\bf 174} (1995) 57--92, \href{https://arxiv.org/abs/hep-th/9405109}{{\tt
  hep-th/9405109}}.

\bibitem{HenneauxKnaepenSchomblond1997}
M.~Henneaux, B.~Knaepen, and C.~Schomblond, ``Characteristic cohomology of
  {$p$}-form gauge theories,'' {\em Commun. Math. Phys.} {\bf 186} (1997)
  137--165, \href{https://arxiv.org/abs/hep-th/9606181}{{\tt hep-th/9606181}}.

\bibitem{BeckerBecker1996}
K.~Becker and M.~Becker, ``{M}-Theory on Eight-Manifolds,'' {\em Nucl. Phys. B}
  {\bf 477} (1996) 155--167, \href{https://arxiv.org/abs/hep-th/9605053}{{\tt
  hep-th/9605053}}.

\bibitem{Movshev2011}
M.~V. Movshev, ``Geometry of a Desingularization of Eleven-Dimensional
  Gravitational Spinors,'' 2011.
\newblock \href{https://arxiv.org/abs/1105.0127v3}{arXiv:1105.0127v3}.

\bibitem{MovshevSchwarzXu2012}
M.~V. Movshev, A.~Schwarz, and R.~Xu, ``Homology of Lie algebra of
  supersymmetries and of super {Poincar{\'e}} Lie algebra,'' {\em Nucl. Phys.
  B} {\bf 854} (2012) 483--503, \href{https://arxiv.org/abs/1106.0335}{{\tt
  1106.0335}}.

\bibitem{Brandt2013}
F.~Brandt, ``Supersymmetry algebra cohomology {IV}: Primitive elements in all
  dimensions from {$D=4$} to {$D=11$},'' {\em J. Math. Phys.} {\bf 54} (2013)
  052302, \href{https://arxiv.org/abs/1303.6211}{{\tt 1303.6211}}.

\bibitem{ElvangHuang2015}
H.~Elvang and Y.-t. Huang, {\em Scattering Amplitudes in Gauge Theory and
  Gravity}.
\newblock Cambridge University Press, 2015.
\newblock \href{https://doi.org/10.1017/CBO9781107706620.004}{Chapter 2, Spinor
  helicity formalism}.

\bibitem{Tseytlin2000}
A.~A. Tseytlin, ``{$R^4$ terms in 11 dimensions and conformal anomaly of
  $(2,0)$ theory},'' 2000.
\newblock \href{https://arxiv.org/abs/hep-th/0005072}{arXiv:hep-th/0005072}.

\bibitem{Michishita2016}
Y.~Michishita, ``A Master Action for {D=11} Supergravity in the Component
  Formulation,'' 2016.
\newblock \href{https://arxiv.org/abs/1606.08171v2}{arXiv:1606.08171v2}.

\bibitem{HyakutakeOgushi2006}
Y.~Hyakutake and S.~Ogushi, ``{Higher Derivative Corrections to Eleven
  Dimensional Supergravity via Local Supersymmetry},'' 2006.
\newblock \href{https://arxiv.org/abs/hep-th/0601092}{arXiv:hep-th/0601092}.

\bibitem{Hyakutake}
Y.~Hyakutake, ``Toward the determination of {$R^3F^2$} terms in {M}-theory,''
  2007.
\newblock
  \href{https://arxiv.org/abs/hep-th/0703154v2}{arXiv:hep-th/0703154v2}.

\bibitem{CoimbraMinasian2017}
A.~Coimbra and R.~Minasian, ``{M-theoretic Lichnerowicz formula and
  supersymmetry},'' 2017.
\newblock \href{https://arxiv.org/abs/1705.04330}{arXiv:1705.04330}.

\bibitem{PeetersVanhoveWesterberg2000}
K.~Peeters, P.~Vanhove, and A.~Westerberg, ``{Supersymmetric higher-derivative
  actions in ten and eleven dimensions, the associated superalgebras and their
  formulation in superspace},'' 2000.
\newblock \href{https://arxiv.org/abs/hep-th/0010167}{arXiv:hep-th/0010167}.

\bibitem{CederwallEtAl2004}
M.~Cederwall, U.~Gran, B.~E.~W. Nilsson, and D.~Tsimpis, ``{Supersymmetric
  Corrections to Eleven-Dimensional Supergravity},'' 2004.
\newblock \href{https://arxiv.org/abs/hep-th/0409107}{arXiv:hep-th/0409107}.

\bibitem{Rajaraman2005}
A.~Rajaraman, ``{On the supersymmetric completion of the $R^4$ term in
  M-theory},'' 2005.
\newblock \href{https://arxiv.org/abs/hep-th/0512333}{arXiv:hep-th/0512333}.

\bibitem{PPS}
K.~Peeters, J.~Plefka, and S.~Stern, ``Higher-derivative gauge field terms in
  the {M}-theory action,'' 2005.
\newblock \href{https://arxiv.org/abs/hep-th/0507178}{arXiv:hep-th/0507178}.

\bibitem{AggarwalEtAl2025}
A.~Aggarwal, S.~Chakrabarti, S.~W. Hsia, A.~R. Kamal, and L.~Wulff, ``{One loop
  in $D=11$ vs $D=10$: 4-point check},'' 2025.
\newblock \href{https://arxiv.org/abs/2506.16391}{arXiv:2506.16391}.

\bibitem{LiuMinasian2013BField}
J.~T. Liu and R.~Minasian, ``Higher-derivative couplings in string theory:
  dualities and the {B}-field,'' {\em Nucl. Phys. B} {\bf 874} (2013) 413--470,
  \href{https://arxiv.org/abs/1304.3137}{{\tt 1304.3137}}.

\bibitem{LiuMinasian2019}
J.~T. Liu and R.~Minasian, ``{Higher-derivative couplings in string theory:
  five-point contact terms},'' 2019.
\newblock \href{https://arxiv.org/abs/1912.10974}{arXiv:1912.10974}.

\bibitem{HILW}
A.~Herderschee, V.~Ivo, H.~W. Lin, and Y.~Wang, ``Completing the Leading
  Stringy Corrections to Type {II} Supergravity,'' 2026.
\newblock \href{https://arxiv.org/abs/2612.25096v1}{arXiv:2612.25096v1}.

\bibitem{Garousi}
M.~R. Garousi, ``Minimal gauge invariant couplings at order {$\ell_p^6$} in
  {M}-theory,'' 2021.
\newblock \href{https://arxiv.org/abs/2102.00639v2}{arXiv:2102.00639v2}.

\bibitem{HenningEtAl2017}
B.~Henning, X.~Lu, T.~Melia, and H.~Murayama, ``{Operator bases, $S$-matrices,
  and their partition functions},'' 2017.
\newblock \href{https://arxiv.org/abs/1706.08520}{arXiv:1706.08520}.

\bibitem{FOF}
J.~Figueroa-O'Farrill, ``Symmetric {M}-theory backgrounds,'' 2011.
\newblock \href{https://arxiv.org/abs/1112.4967}{arXiv:1112.4967}.

\bibitem{Wulff}
L.~Wulff, ``All symmetric space solutions of eleven-dimensional supergravity,''
  2016.
\newblock \href{https://arxiv.org/abs/1611.06139}{arXiv:1611.06139}.

\bibitem{BG}
N.~Bobev and F.~F. Gautason, ``The eight-derivative action of
  eleven-dimensional supergravity,'' 2026.
\newblock \href{https://arxiv.org/abs/2612.29286v1}{arXiv:2612.29286v1}.

\bibitem{BenincasaCachazo2007}
P.~Benincasa and F.~Cachazo, ``Consistency Conditions on the {S}-Matrix of
  Massless Particles,'' 2007.
\newblock \href{https://arxiv.org/abs/0705.4305v2}{arXiv:0705.4305v2}.

\bibitem{CheungEtAl2016Soft}
C.~Cheung, K.~Kampf, J.~Novotn{\'y}, C.-H. Shen, and J.~Trnka, ``On-Shell
  Recursion Relations for Effective Field Theories,'' {\em Phys. Rev. Lett.}
  {\bf 116} (2016) 041601, \href{https://arxiv.org/abs/1509.03309}{{\tt
  1509.03309}}.

\bibitem{GodazgarEtAl2014}
H.~Godazgar, M.~Godazgar, O.~Hohm, H.~Nicolai, and H.~Samtleben,
  ``Supersymmetric {$E_{7(7)}$} Exceptional Field Theory,'' {\em JHEP} {\bf 09}
  (2014) 044, \href{https://arxiv.org/abs/1406.3235}{{\tt 1406.3235}}.

\end{thebibliography}
\end{document}